\documentclass[11pt,letterpaper]{article}
\usepackage[margin=1in]{geometry}
\usepackage{amsmath,amssymb,amsthm}
\usepackage{booktabs}
\usepackage[hidelinks]{hyperref}
\newif\ifanonymous
\anonymousfalse
\hypersetup{pdftitle={Finding largest convex and empty convex subsets in near-quadratic time},
  pdfsubject={Computational geometry}}
\newtheorem{theorem}{Theorem}[section]
\newtheorem{lemma}[theorem]{Lemma}
\newtheorem{corollary}[theorem]{Corollary}
\theoremstyle{definition}
\newtheorem{definition}[theorem]{Definition}
\newcommand{\conv}{\operatorname{conv}}
\newcommand{\sg}{\sigma}
\newcommand{\CC}{\mathcal C}
\newcommand{\ymin}{y_{\min}}
\newcommand{\ymax}{y_{\max}}
\newcommand{\arxivref}[1]{\href{https://arxiv.org/abs/#1}{arXiv:#1}}

\newcommand{\eps}{\varepsilon}
\newcommand{\ori}{\operatorname{orient}}
\title{Finding largest convex and empty convex subsets\\
in near-quadratic time}
\ifanonymous
  \hypersetup{pdfauthor={}}
  \author{}
\else
  \hypersetup{pdfauthor={Shucheng Chi}}
  \author{Shucheng Chi\\
    \normalsize Huawei Technologies Co., Ltd.\\
    \normalsize\href{mailto:chishuchengggg@gmail.com}{\texttt{chishuchengggg@gmail.com}}}
\fi
\date{}

\newcommand{\Cont}{\operatorname{Cont}}
\begin{document}
\maketitle

\begin{abstract}
Given $n$ points in the plane, we find a largest subset in convex
position in $O(n^2\log^2 n)$ time, even when some points are collinear. For points
in general position we find a largest empty convex subset in
$O(n^2\log n)$ time, requiring the hull's interior to contain no input point. Both algorithms
are deterministic on an exact real RAM. The ordinary algorithm uses unit-cost
arithmetic on integers of up to $O(n^2\log^2 n)$ bits. For polynomially
bounded integer coordinates on a word RAM with $O(\log n)$-bit words,
we give an $O(n^{7/3}\log^{5/3}n)$ algorithm for the ordinary problem
and retain the $O(n^2\log n)$ bound for the empty problem.
Both problems previously had cubic worst-case time bounds.

We build convex polygons by extending chains. For the ordinary
problem, a vertex and a supporting line through it specify where
to start a search. We show that fewer starts suffice as the chains
grow longer. On the real RAM we test many starts in one angular
sweep by packing path counts into an integer. For the empty problem,
we group chains that end at the same vertex and admit the same
extensions, and process the extensions once per group.
\end{abstract}
\ifanonymous\clearpage\fi

\section{Introduction}

How many of the given points can be vertices of one convex polygon?
What if its interior must be empty? The Erd\H{o}s--Szekeres problems
ask for guarantees over all point sets of a given size in general
position~\cite{MS00}. We seek the optimum for the given set.

\begin{definition}\label{def:problems}
Let $P$ be a set of $n$ distinct planar points. A subset $S$ is in
\emph{convex position} if every point of $S$ is a vertex of $\conv(S)$.
The \emph{largest convex subset} problem maximizes $|S|$ subject to
this condition. The \emph{largest empty convex subset} problem also
requires $\operatorname{int}(\conv(S))\cap P=\varnothing$.
\end{definition}

In the \emph{ordinary} problem, unselected points may lie inside
the hull or on its edges. For the empty problem we assume
\emph{general position} (no three input points are collinear).

\paragraph{Previous work.}
Chv\'atal and Klincsek~\cite{CK80} solved the ordinary problem in
cubic time in 1980, and Avis and Rappaport~\cite{AR85} obtained
the same bound for the empty problem in 1985. Edelsbrunner and
Guibas~\cite[Section~5.1]{EG89} solved both in $O(n^3)$ time and
$O(n)$ space. For the empty problem, Dobkin, Edelsbrunner and
Overmars~\cite[Theorem~6]{DEO90} gave an $O(T)$ algorithm, where
$T$ counts empty triangles. For points in convex position $T=\binom n3$.

Durocher, Keil, Mehrabi and Mondal~\cite{DKMM23} asked whether
cubic time is optimal for the ordinary problem. Recent work on
rectilinear hulls~\cite[p.~2]{FHPS26} records cubic time as the
best known worst-case bound for both problems.

\subsection{Main results}

All algorithms are deterministic and return the vertices in cyclic
order. On the \emph{exact real RAM}, addition, subtraction, multiplication,
division and comparison cost one step regardless of operand size.
We use standard word operations on $O(\log n)$-bit indices. We assume
no floor operation or bit access on real registers. Our \emph{word RAM}
bounds use $O(\log n)$-bit words and polynomially bounded integer coordinates.

\begin{theorem}[Largest empty convex subset]\label{thm:empty}
For $n$ points in general position, a largest empty convex subset
can be found in $O(n^2\log n)$ time and $O(n\log n)$ working space
on either model under its input assumptions.
\end{theorem}

\begin{theorem}[Largest convex subset, packed counts]\label{thm:packed}
For $n$ distinct planar points, a largest convex subset can be found
in $O(n^2\log^2 n)$ time on the exact real RAM. The algorithm uses
packed integers of up to $O(n^2\log^2 n)$ bits.
\end{theorem}

Theorem~\ref{thm:packed} answers the question of Durocher et al.\
in the negative. Even for small coordinates it uses unit-cost arithmetic
on long integers, so the analysis gives no near-quadratic word RAM bound.

\begin{theorem}[Largest convex subset, short words]\label{thm:main}
For $n$ distinct planar points with polynomially bounded integer
coordinates, a largest convex subset can be found in
$O(n^{7/3}\log^{5/3}n)$ time on the word RAM. The same algorithm and
time bound apply to arbitrary real coordinates on the exact real RAM.
\end{theorem}

The two ordinary algorithms allow collinearities and use the same
real RAM operations. Theorem~\ref{thm:main} tests each start separately.

\medskip
\noindent\textbf{Lean formalization.}
ConvexLean R33~\cite{ConvexLean} verifies
Theorems~\ref{thm:empty}--\ref{thm:main} in Lean~4.
See the \hyperref[sec:lean]{scope note} on page~\pageref{sec:lean},
the \href{https://github.com/ebworm/ConvexLean/releases/tag/r33-arxiv-v1}{GitHub release} and the Zenodo archive
(\href{https://doi.org/10.5281/zenodo.25825094}{doi:10.5281/zenodo.25825094}).

\subsection{Representing all solutions}

We list a polygon in \emph{canonical order}, counterclockwise from its leftmost vertex, breaking ties by increasing
height. In a directed acyclic graph (DAG), a source-to-sink path
spells this word by emitting at most one point per node. Size counts
nodes and arcs. Paths with different starts may share nodes.

\begin{theorem}[Representing all polygons]\label{thm:representation}
For $n$ points in general position the worst-case minimum size
of a DAG representing all convex polygons in canonical order is as follows.
\[
\begin{array}{lcc}
\toprule
 & \text{One prescribed leftmost vertex} & \text{All leftmost vertices}\\
\midrule
\text{Empty} & \Theta(n\log n) & \Theta(n^2\log n)\\
\text{Ordinary} & \Theta(n^2) & \Theta(n^3)\\
\bottomrule
\end{array}
\]
The upper bounds give exactly one path per polygon. The lower
bounds hold even if several paths may represent the same polygon.
All four bounds hold also when only hexagons are to be represented.
\end{theorem}

For Theorem~\ref{thm:empty} we process one leftmost vertex at a time
and discard its DAG. Keeping all of them gives the first row.
For ordinary hexagons the cubic lower bound persists even if each
set may choose its own output order (Theorem~\ref{thm:order}).

\subsection{Geometric applications}\label{sec:appoverview}

Our construction for empty convex polygons gives the bounds in
Table~\ref{tab:consequences}. To our knowledge, we give the first
worst-case subcubic algorithms for the following three problems
in general position.
We count convex and nonconvex empty quadrilaterals separately,
settling the case $k=4$ of a question of Sung and
Bae~\cite[Section~5]{SB22}. We find a maximum-area empty convex
polygon with vertices in the input set. We also find a maximum
clique in the visibility graph of a simple polygon given by its
vertex coordinates in boundary order.

\begin{table}[!ht]
\centering\small
\caption{Bounds in general position on the exact real RAM. Rows 1--2
count arithmetic operations, the rest give times. Here $T$ counts
empty triangles and $m$ counts visible pairs including sides.
The earlier triangle bound was announced in a seminar. Quadrilaterals
are boundary cycles up to rotation and reversal. Several can share
a vertex set.}
\label{tab:consequences}
\smallskip
\renewcommand{\arraystretch}{1.08}
\begin{tabular*}{\linewidth}{@{\extracolsep{\fill}}lll@{}}
\toprule
Problem & Earlier bound & This paper\\
\midrule
Count all empty convex polygons & $O(T)$ \cite{Bae22} & $O(n^2\log n)$\\
Counts for each size $3,\ldots,k$ & $O(kT)$ \cite{Bae22} & $O(kn^2\log n)$\\
Count empty triangles & $O(n^2\log^2 n)$ \cite{Dobbins26} & $O(n^2\log n)$\\
Count convex and nonconvex empty $4$-gons & $O(T)$ \cite{SB21} & $O(n^2\log n)$\\
Maximum-area empty convex polygon & $O(n^3)$ \cite{BS11,DHT14} & $O(n^2\log^4 n)$\\
Maximum-area empty convex $k$-gon & $O(kn^3)$ \cite{EORW92} & $O(kn^2\log^4 n)$\\
Maximum clique in a polygon visibility graph & $O(nm)$ \cite{CS15} & $O(m\log n)$\\
\bottomrule
\end{tabular*}
\end{table}

For quadrilaterals we count empty triangles on each side of every
segment without listing them. For area we group possible last edges
and maximize their contributions by linear optimization in three
dimensions. For cliques we recover visibility among neighbors of a
vertex from at most two terrains. Section~\ref{sec:apps} gives the
proofs and derives further consequences for vertex weights, convex
covers, envelopes of lines and farthest-point Voronoi diagrams.

\paragraph{Proof guide.}\label{sec:allresults}
Section~\ref{sec:paths} gives the two chain descriptions. The empty
problem uses the construction in Theorem~\ref{thm:clique}, proved in
Sections~\ref{sec:cliques}--\ref{sec:terrain} and Appendix~\ref{app:sweep}.
The two ordinary algorithms share the choice of supporting lines
but test them differently.

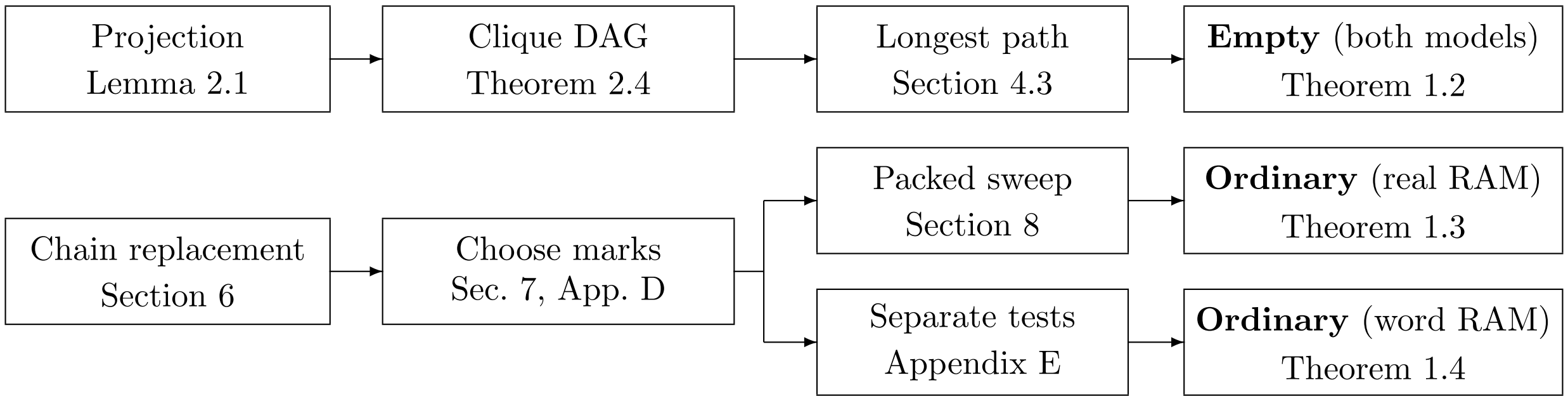
\begin{center}
\small
\setlength{\unitlength}{1pt}
\setlength{\fboxrule}{0.35pt}
\begin{picture}(462,116)
\newcommand{\proofbox}[5]{\put(#1,#2){\framebox(#3,31){\shortstack{#4\\[2pt]#5}}}}
\proofbox{0}{84}{96}{Projection}{Lemma~\ref{lem:projection}}
\proofbox{112}{84}{104}{Clique DAG}{Theorem~\ref{thm:clique}}
\proofbox{241}{84}{92}{Longest path}{Section~\ref{sec:terrain-arithmetic}}
\proofbox{350}{84}{112}{\textbf{Empty} (both models)}{Theorem~\ref{thm:empty}}
\put(96,99.5){\vector(1,0){16}}
\put(216,99.5){\vector(1,0){25}}
\put(333,99.5){\vector(1,0){17}}
\proofbox{0}{21}{96}{Chain replacement}{Section~\ref{sec:algorithm}}
\proofbox{112}{21}{104}{Choose marks}{Sec.~\ref{sec:time}, App.~\ref{app:crossings}}
\put(96,36.5){\vector(1,0){16}}
\put(216,36.5){\line(1,0){9}}
\put(225,15.5){\line(0,1){42}}
\put(225,57.5){\vector(1,0){16}}
\put(225,15.5){\vector(1,0){16}}
\proofbox{241}{42}{92}{Packed sweep}{Section~\ref{sec:packed}}
\proofbox{241}{0}{92}{Separate tests}{Appendix~\ref{app:separate}}
\put(333,57.5){\vector(1,0){17}}
\put(333,15.5){\vector(1,0){17}}
\proofbox{350}{42}{112}{\textbf{Ordinary} (real RAM)}{Theorem~\ref{thm:packed}}
\proofbox{350}{0}{112}{\textbf{Ordinary} (word RAM)}{Theorem~\ref{thm:main}}
\end{picture}
\end{center}

Appendix~\ref{sec:words} verifies both word RAM bounds. The
representation lower bounds in Theorem~\ref{thm:representation}
are independent of the optimization algorithms. See
Section~\ref{sec:cubic} and Appendix~\ref{app:order} for ordinary
polygons and Appendix~\ref{app:empty-lower} for empty polygons.

\section{What a chain prefix determines}\label{sec:paths}

Fixing the leftmost vertex leaves a longest chain problem. The last
edge determines which turns are possible, giving up to $n^2$ states
for each of $n$ starts. Which of these states can we dispense with?

For a prefix $U$, let $\Cont(U)$ be the set of suffixes $W$ for
which $UW$ is feasible. Suppose $U$ and $V$ end at the same vertex.
If $\Cont(U)=\Cont(V)$, both prefixes can share a state. If
$|U|=|V|$ and $\Cont(U)\subseteq\Cont(V)$, we may replace $U$ by
$V$ in any optimum. Under strict inclusion, sharing a state would
also allow $U$ to take a forbidden suffix.

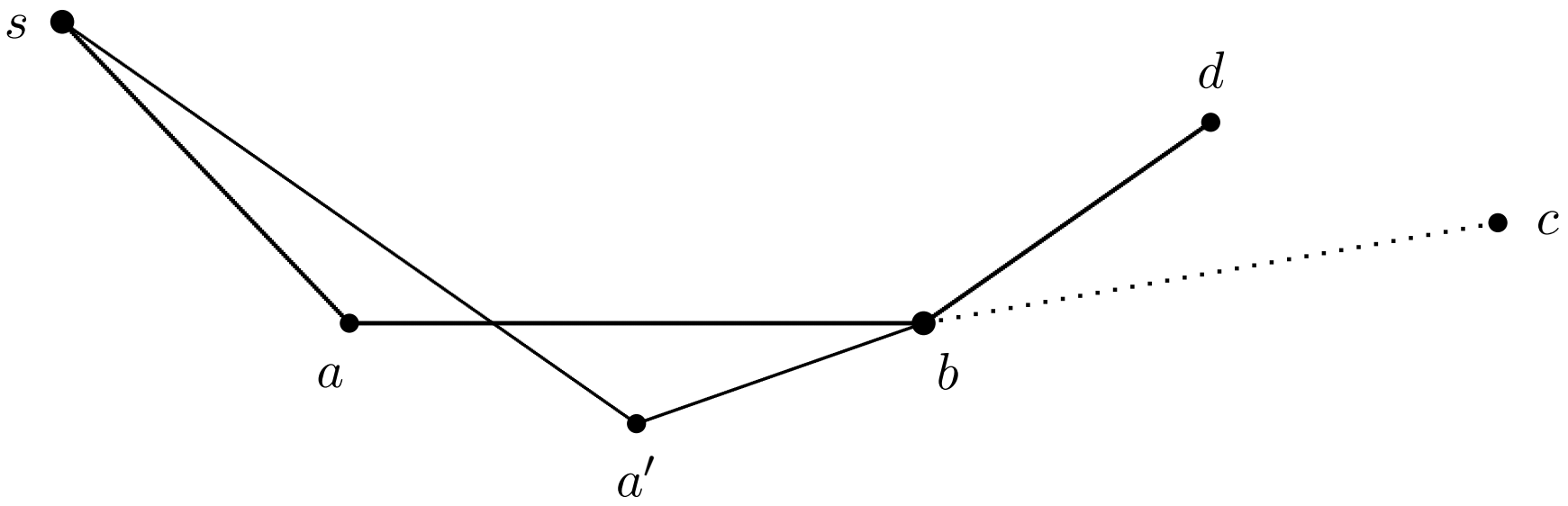
\begin{figure}[!ht]
\centering
\setlength{\unitlength}{1pt}
\begin{picture}(348,115)(-18,0)
\normalsize
% Abscissae scaled by 60, ordinates by 21.
\linethickness{0.85pt}
\qbezier(0,105)(30,73.5)(60,42)
\qbezier(60,42)(120,42)(180,42)
\linethickness{0.6pt}
\qbezier(0,105)(60,63)(120,21)
\qbezier(120,21)(150,31.5)(180,42)
\linethickness{0.85pt}
\qbezier(180,42)(210,63)(240,84)
\qbezier[33](180,42)(240,52.5)(300,63)
\put(0,105){\circle*{4.5}}\put(-7,104){\makebox(0,0)[r]{$s$}}
\put(60,42){\circle*{4}}\put(56,31){\makebox(0,0){$a$}}
\put(120,21){\circle*{4}}\put(120,10){\makebox(0,0){$a'$}}
\put(180,42){\circle*{4.5}}\put(185,32){\makebox(0,0){$b$}}
\put(240,84){\circle*{4}}\put(240,95){\makebox(0,0){$d$}}
\put(300,63){\circle*{4}}\put(308,63){\makebox(0,0)[l]{$c$}}
\end{picture}
\caption{The two prefixes meet at $b$. The points have horizontal
coordinates $0$ through $5$ and heights $5,2,1,2,4,3$ in this order.
The point $d$ blocks the dotted chord $bc$.}
\label{fig:prefix}
\end{figure}

\paragraph{The same two prefixes under both rules.}
Read the points in Figure~\ref{fig:prefix} from left to right.
First require that the slopes of consecutive edges increase strictly.
Then require in addition
that every pair of selected points see one another, meaning that
their chord passes strictly above every intervening input point. Lemma~\ref{lem:projection} derives these
two rules from the polygon problems.

The prefixes $V=sab$ and $U=sa'b$ satisfy both rules. Their last slopes
are $0$ and $1$, respectively. The candidate edges $bd$ and $bc$
have slopes $2$ and $1/2$. Both prefixes can take $bd$, and neither
can then take $dc$. Only $V$ can take $bc$ under the increasing-slope
rule. Requiring visibility removes just this distinguishing suffix.
Writing $\eps$ for the empty word, we get
\[
\begin{array}{lcc}
\toprule
 &\Cont(U)&\Cont(V)\\
\midrule
\text{Increasing slopes and visibility}&\{\eps,d\}&\{\eps,d\}\\
\text{Increasing slopes alone}&\{\eps,d\}&\{\eps,d,c\}\\
\bottomrule
\end{array}
\]

\paragraph{Conventions.}
We write $[n]=\{1,\ldots,n\}$ and use base-two logarithms.
For $n\le2$ return all points in lexicographic order. For a larger
collinear set return its two extremes in the ordinary problem.
Otherwise a minimum-area nondegenerate triangle has empty interior,
since an interior point gives a smaller triangle. Henceforth a
polygon has at least three vertices.

\subsection{From polygons to chains}\label{sec:reduction}

\paragraph{Coordinates.}
We use coordinates in which the horizontal order is strict.
Let $\ymin$ and $\ymax$ be the extreme vertical coordinates, and let
$\delta$ be the smallest positive difference between distinct
$x$-coordinates. Apply the shear
\[
  (x,y)\longmapsto
  \left(x+\frac{\delta y}{2(1+\ymax-\ymin)},y\right).
\]
The shear preserves the order of distinct $x$-coordinates, breaks
ties by increasing $y$, and preserves orientation and emptiness. Write
$\sg(p,q)=(y_q-y_p)/(x_q-x_p)$ for $x_p<x_q$, and
$\ori(a,b,c)=\det(b-a,c-a)$, positive for a left turn. A chain lists points in increasing horizontal order. Its length is its number of edges. It is
\emph{increasing} if its consecutive slopes increase strictly,
and \emph{decreasing} if they decrease strictly.

\paragraph{Fixing the leftmost vertex.}
Assume general position for the projection. Fix the leftmost
vertex $p$ of a polygon, called its \emph{anchor}. Skip an anchor with fewer than two points to its right.
Translate $p$ to the origin and apply the following projective transformation
of Edelsbrunner and Guibas~\cite[Section~5.1]{EG89} to the
points to its right.
\begin{equation}\label{eq:project}
                (x,y)\longmapsto (t,z)=(y/x,1/x).
\end{equation}
The new horizontal order is the order of the directions from $p$.
A \emph{terrain} is a sequence of points in strict horizontal
order, joined by consecutive segments. Two terrain vertices see
one another if every intervening vertex is strictly below their
chord. In particular consecutive vertices see one another.
The \emph{visibility graph} has an edge for each visible pair.

\begin{lemma}\label{lem:projection}
Let $q_1,\ldots,q_k$ lie to the right of $p$ in increasing angular
order about $p$, with $k\ge2$.
\begin{enumerate}\setlength{\itemsep}{1pt}
\item The list $p,q_1,\ldots,q_k$ gives a convex polygon in
counterclockwise order if and only if the images of the $q_i$
form an increasing chain.
\item It gives an empty convex polygon if and only if the images
of the $q_i$ form a clique of the terrain visibility graph.
\end{enumerate}
\end{lemma}
\begin{proof}
The transformation divides the orientation determinant of
three rightward points by the product of their positive
$x$-coordinates. This follows by multiplying the rows
$(y/x,1/x,1)$ by $x$ and permuting the columns cyclically.
Thus a left turn at an internal $q_i$ is exactly an increase
in slope. The three turns involving $p$ are left turns by
angular order. The triangles $pq_iq_{i+1}$ have disjoint
interiors by the same order, so the polygon is simple. This
proves the first assertion.

Write the line through two rightward points $q,r$ as $ax+by=1$.
For an input point in a direction strictly between theirs, lying
inside $\triangle pqr$ means $ax+by<1$, or $z>a+bt$. Thus the
triangle is empty exactly when the images of $q,r$ see one another.
Every such triangle within an empty convex polygon is empty.
Conversely, visibility of each pair two positions apart puts the
middle vertex below the chord in the image, giving convexity by
the first assertion. Visibility of consecutive selected points
makes the fan triangles empty. General position excludes extra
points on the fan diagonals.
\end{proof}

\subsection{Representing a family of solutions}

\begin{definition}\label{def:dag}
A \emph{path representation} of a finite set of words is a DAG
with a designated source and sink. Each node carries one letter
or the empty label $\eps$, and both terminals carry $\eps$.
Reading the nonempty labels of the source-to-sink paths gives
exactly the prescribed words. The representation is
\emph{unambiguous} if each word has exactly one path. Its size
is the number of nodes plus the number of arcs.
\end{definition}

A polygon gives the word specified in Theorem~\ref{thm:representation},
without repeating the first vertex. For an ordered graph we list
each clique in increasing vertex order, including the empty word.
Call this representation a \emph{clique DAG}. We will use one
simple observation about sharing a labeled node. It is the usual
fooling set argument for automata~\cite{GS96}.

\begin{lemma}[Splicing]\label{lem:splice}
If paths spelling $U a V$ and $U'a V'$ use the same node for
the indicated letter $a$, the graph also spells $U a V'$ and
$U'a V$.
\end{lemma}
\begin{proof}
Exchange the suffixes after the common node. Each resulting walk
is a path since the graph is acyclic.
\end{proof}

\subsection{The graph for the empty problem}

The visibility graph of a terrain satisfies the \emph{X-property},
also called the capped condition~\cite{DKMW23,CY25}. It states that
\begin{equation}\label{eq:xprop}
       a<b<c<d,\qquad ac,bd\in E\quad\Longrightarrow\quad ad\in E .
\end{equation}
Indeed, $b$ is below $ac$ and $c$ is below $bd$. Thus
$\sg(a,c)<\sg(b,c)<\sg(b,d)$. It follows that $d$ lies above
the extension of $ac$ and $a$ above the extension of $bd$.
The chord $ad$ therefore passes above every intervening vertex.

For capped graphs, \cite[Proposition~5.1]{DKMW23} gives a polynomial-time
algorithm for clique number, \cite[Theorem~15]{CY25} covers the edges
by bicliques of total size $O(n\log^3 n)$, and
\cite[Theorem~6]{CS26} gives $O(\log^2 n)$-bit adjacency labels.
Our task is to compose edge choices so that every path spells a
clique and every clique has just one path.

\begin{theorem}\label{thm:clique}
Every ordered graph on $n$ vertices with the X-property admits
an unambiguous clique DAG of size $O(n\log n)$. Given the order
and $m$ edges, it can be built in $O(m+n\log n)$ time. Given
instead the coordinates of a terrain in general position, its
clique DAG can be built in $O(n\log n)$ time. Both constructions
use $O(n\log n)$ additional space. Some terrains require
$\Omega(n\log n)$ labeled nodes even with ambiguity.
\end{theorem}

For each anchor take the cliques of size at least two and prepend
the anchor. Lemma~\ref{lem:projection} gives exactly one path per
empty polygon. A longest path for each anchor suffices for
Theorem~\ref{thm:empty}. Sections~\ref{sec:cliques} and~\ref{sec:terrain}
give the construction. Appendix~\ref{app:empty-lower} proves the lower
bound and extends it to graphs shared by all anchors.

\subsection{Connecting the groups without listing the edges}\label{sec:preview-empty}

The X-property reduces clique membership to checking pairs at
distance one and two in the word. After $x,v$, the possible next
vertices are the successors of $v$ adjacent to $x$. They form a
suffix of the successor list. Predecessors with the same suffix
can share a copy of $v$, since $x$ no longer matters after the
next step.

Recursively bisect the order. At a cut with halves $L,R$ of size $s$,
let $f(x)$ be the first neighbor of $x\in L$ in $R$, and $g(y)$ the
last neighbor of $y\in R$ in $L$. With defaults $+\infty$ and $-\infty$, respectively, the X-property gives
\[
        xy\in E \quad\Longleftrightarrow\quad f(x)\le y
                                     \ \text{and}\ x\le g(y).
\]
Sweep $y$ through $R$, activating key $x$ at $f(x)$ and querying
active keys through $g(y)$. Each key stores the current group of
successors of $x$. When must we start a new group?

\medskip
\noindent
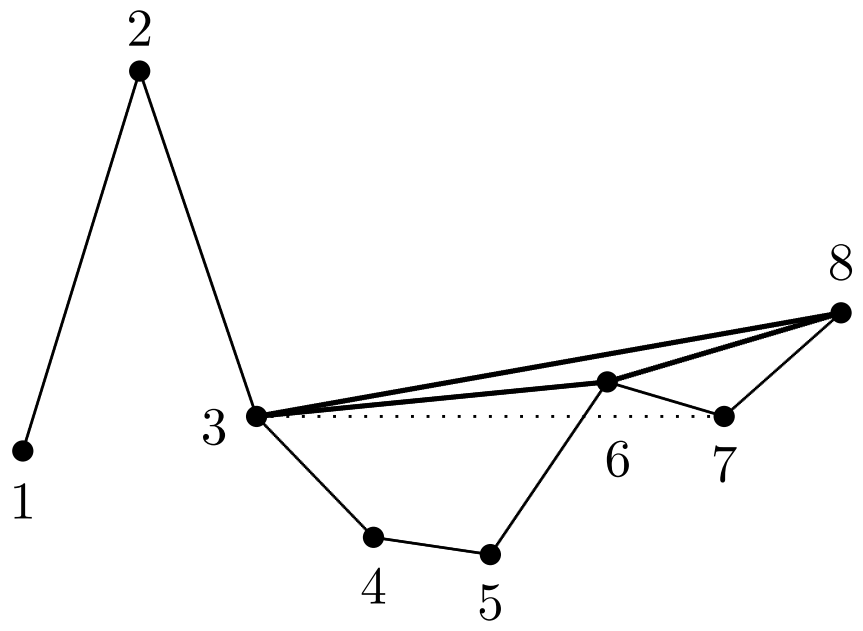
\begin{minipage}[c]{.38\linewidth}
\centering
\setlength{\unitlength}{1pt}
\begin{picture}(168,118)(-6,-14)
\small
% The terrain has abscissae 1,...,8. Horizontal step 22, vertical step 3.25.
\linethickness{0.48pt}
\qbezier(0,19.5)(11,55.25)(22,91)
\qbezier(22,91)(33,58.5)(44,26)
\qbezier(44,26)(55,14.625)(66,3.25)
\qbezier(66,3.25)(77,1.625)(88,0)
\qbezier(88,0)(99,16.25)(110,32.5)
\qbezier(110,32.5)(121,29.25)(132,26)
\qbezier(132,26)(143,35.75)(154,45.5)
\linethickness{0.9pt}
\qbezier(44,26)(77,29.25)(110,32.5)
\qbezier(110,32.5)(132,39)(154,45.5)
\qbezier(44,26)(99,35.75)(154,45.5)
\linethickness{0.55pt}
\qbezier[30](44,26)(88,26)(132,26)
\put(0,19.5){\circle*{3.6}}\put(0,10){\makebox(0,0){$1$}}
\put(22,91){\circle*{3.6}}\put(22,99){\makebox(0,0){$2$}}
\put(44,26){\circle*{4.2}}\put(36,24){\makebox(0,0){$3$}}
\put(66,3.25){\circle*{3.6}}\put(66,-6){\makebox(0,0){$4$}}
\put(88,0){\circle*{3.6}}\put(88,-9){\makebox(0,0){$5$}}
\put(110,32.5){\circle*{4.2}}\put(112,18){\makebox(0,0){$6$}}
\put(132,26){\circle*{3.6}}\put(132,17){\makebox(0,0){$7$}}
\put(154,45.5){\circle*{4.2}}\put(154,55){\makebox(0,0){$8$}}
\end{picture}
\end{minipage}\hfill
\begin{minipage}[c]{.597\linewidth}
\textbf{A predecessor outside the cut.}
Take the terrain with abscissae $1,\ldots,8$ and heights
$(-2,20,0,-7,-8,2,0,6)$. At the cut $L=\{5,6\}$, $R=\{7,8\}$,
vertex $6$ sees both successors. Its only predecessor in $L$,
vertex $5$, sees neither. But $3$ sees $6$ and $8$, while $6$
blocks the dotted chord from $3$ to $7$. Thus $(3,6,8)$ is a
clique and $(3,6,7)$ is not. The two successors need separate groups.
\end{minipage}
\medskip

\noindent
Vertex $6$ must be the first neighbor of $7$ in $L$. If $5$ saw
$7$, the edges $(3,6)$ and $(5,7)$ would force $(3,7)$. Thus we
change key $6$ before $8$ without inspecting $3$. More
generally, after each $y$ with a neighbor in $L$, we change the key
of its first such neighbor before the next position, if any.
This is rule (C2) of Section~\ref{sec:cliques}. Including changes
due to predecessors inside $L$ and the two reflected rules for
splitting queries still gives only $O(s)$ events
(Lemma~\ref{lem:sweepgroups}).

A segment tree connects the groups in $O(s\log(2s))$ time per cut.
On a terrain, individual ray searches find the cut arrays in the
same time. This already gives an $O(n^2\log^2 n)$ algorithm
(Section~\ref{sec:baseline}).

\paragraph{Saving a logarithm.}
For $z\in L$ let $r(z)$ be its last neighbor to the right in $L$,
or $z$ if none exists. When $r(z)>z$, the first neighbor $f(z)$
across the cut is the first point in $R$ above the ray from $z$
through $r(z)$, if any. For $z<z'<r(z)$ with finite $f(z),f(z')$,
the X-property forces $f(z)\le f(z')$. Thus a long edge orders both
the ray answers and the times at which keys become active.

We use this order twice. Batches of rays with ordered answers can
be partitioned by a binary search at each split of the target
interval (Lemma~\ref{lem:raybatch}). For the sweep, ordered events
occupy few squares in a grid of times and keys, so successive queries
can share large parts of the tree (Appendix~\ref{app:sweep}).
At a larger cut, a previously crossing edge becomes internal. Charging the cost
of short edges across successive cuts gives $O(n\log n)$ time per
terrain (Lemma~\ref{lem:amort}).

\subsection{Fewer starts for longer chains}\label{sec:preview-rounds}

Section~\ref{sec:cubic} gives a family of $\Omega(n^3)$ ordinary hexagons.
For any two with the same third vertex, at least one exchange of
suffixes at that vertex fails. By Lemma~\ref{lem:splice} each needs
a separate node there. For optimization, an exchange that works
in just one direction can suffice.

Split a polygon at its horizontal extremes. The chord between them
separates the increasing lower chain from the decreasing upper
chain. We can therefore replace part of the lower chain without
consulting the upper one (Lemma~\ref{lem:join}). Among increasing
chains of the same length from $p$ to $q$ with first slope greater
than $\theta$, keep one with minimum last slope. Every next edge
available to any competitor is still available at $q$.

Write $T_\ell(q)$ for this minimum at length $\ell\ge1$, or $+\infty$
if no chain exists. For $x_u<x_q$, we can append $uq$ to some feasible
chain of length $\ell$ ending at $u$ exactly when $T_\ell(u)<\sg(u,q)$.
In the sweep of Section~\ref{sec:layer}, the lines $y_u-\lambda x_u$
and $y_q-\lambda x_q$ meet at precisely this slope. A line enters
just after its threshold and leaves when its point receives an answer.
The key observation is that a point with an answer cannot be a best
predecessor at any later meeting. Thus one layer takes $O(n\log n)$
time. Even constant time per entry would leave a cubic cost if we
computed all lengths from all starts.

\paragraph{A starting condition that survives replacement.}
A \emph{finite mark} $(p,\theta)$ hits a chain if $\theta$ lies strictly
between the incoming and outgoing slopes at $p$. We choose $\theta$ at the midpoint
of a gap between consecutive distinct slopes of input pairs.
It serves two purposes. The line of slope $\theta$ through $p$
supports the polygon, so we can search for it starting at $p$.
Also, when extending the chain from $p$ we can forget its prefix
and just require the first slope to exceed $\theta$.

For each mark we retain one such extension of $h$ edges per
reachable endpoint, choosing one of minimum last slope. If a
mark hits an optimum with at least $h$ edges left on that chain, the retained
extension to the same endpoint can replace those edges. The threshold
protects the turn at $p$ and the last slope protects the turn at the
other end. A new mark hitting the replacement at an internal vertex
therefore hits an optimum, possibly a different one. This lets us
choose the next marks by looking only at the retained extensions.

\paragraph{Why fewer starts suffice.}
Suppose a list contains $m$ increasing chains of $h$ edges on $n$
points, with $h^3\ge n$ and $h\ge3$. Let $D$ be the largest number
hit by one mark. Many chains may share an edge. To draw a simple
graph, keep each segment independently with probability equal to
the number of chains using it between internal vertices divided
by $D$. The expected edge count is $(h-2)m/D$. Adapting Dey's
common-tangent argument~\cite{Dey98}, we bound the expected number
of crossings and deduce $m/D=O((n/h)^{3/2})$.

A deterministic sweep then hits a polynomial-size list with
$O((n/h)^{3/2}\log n)$ marks. We use the more general bound of
Lemma~\ref{lem:hitting} in windows that grow with the extension
length. For Theorem~\ref{thm:main}, we first compute
the largest number $U$ of vertices on an increasing or decreasing
chain. An optimum has at most $2U$ vertices. If $U$ is small, we
test every point as a start. Otherwise we use the
windows of Section~\ref{sec:windows} to select marks, then test
each final mark separately (Appendix~\ref{app:separate}).

\paragraph{Testing many starts together.}
For Theorem~\ref{thm:packed} we save repeated sweeps by testing
the final marks together. The length of the packed integer grows
with the number of marks, so we need a small batch. Both algorithms
select marks by restricting extensions to short intervals in the
horizontal order. On the longer chain of an optimum, one
position starts a dense enough stretch at every scale.

Now sweep directed edges in angular order. A walk of at least
three edges that returns to its own start in one turn traces a
convex polygon. Give the starts distinct indices and encode each
walk by its length and the difference between its starting and ending
indices. All returns to the correct start appear in one block of
digits. Section~\ref{sec:packed} bounds the length of the encoding
and the cost of recovering an optimum.

\section{Representing all cliques}\label{sec:cliques}

The last two vertices suffice to extend a clique, but storing every
pair could take quadratic space. We group the pairs and connect
the groups without listing all edges. Section~\ref{sec:trace} traces
the construction on the eight vertices of Section~\ref{sec:preview-empty}.

\subsection{Grouping the neighbors of a vertex}

Let $G$ be an ordered graph on $[n]$ satisfying~\eqref{eq:xprop}.
An increasing sequence $v_1,\ldots,v_k$ is a clique if and only if
$v_iv_j$ is an edge whenever $1\le j-i\le 2$. Indeed, for $j-i\ge 3$,
the edges $v_iv_{j-1}$ and $v_{i+1}v_j$ exist by induction on $j-i$,
and the X-property gives $v_iv_j$.

At $v$, consider the matrix
\[
 M_v(x,y)=[xy\in E(G)],\qquad
 x<v<y,\quad xv,vy\in E(G),
\]
with both neighbor lists in increasing order. Throughout this section,
\emph{consecutive} predecessors or successors are consecutive in these
lists. Their vertex numbers may have gaps. The ones of $M_v$ form a suffix
of each row and a prefix of each column. For instance, if $xy$ is an
edge and $y'>y$ is a neighbor of $v$, then $xy$ and $vy'$ force $xy'$.
For $x'<x$ with $x'v\in E$, the edges $x'v,xy$ similarly force
$x'y$. Thus the first one in a row can only move to the right as
the predecessor advances. For an all-zero row take this position to
be just past the end.

Partition the predecessors of $v$ into consecutive groups of identical
rows, and its successors into consecutive groups of identical columns.
We may subdivide any group further. A predecessor group and a successor
group are \emph{compatible} if their common entry is one. Give each
predecessor group an input node and each successor group an output node,
all labeled $\eps$. The names refer to the local computation at
$v$. Connect these nodes by an auxiliary DAG in which
the output nodes are sources and the input nodes are sinks. Its
internal nodes carry $\eps$ and have no incident arcs outside it.
We impose one requirement on this DAG.

\paragraph{Connection property.}
For each edge $xy$ with $x<y$ there is exactly one path from
the output at $x$ containing $y$ to the input at $y$ containing $x$.
No other output--input pair is connected. Different paths may
share internal nodes.

Given the connections, each input at $v$ leads to its own copy of $v$.
From this copy a path may stop at the sink or choose any compatible
output. To implement the choice, make a forward list of $\eps$-nodes,
one per output in order, with an arc from each list node to its output.
Enter the list at the first compatible output if one exists. This gives
exactly one way to reach each output in the suffix. A separate copy of
$v$ reached from the source may stop or enter at the beginning of the
list. Add a direct source-to-sink arc for the empty clique.

The local lists and copies cost $O(n)$ plus a constant per group.

\begin{lemma}\label{lem:onepath}
If each input group has identical rows, each output group has
identical columns and the connection property holds, the construction
gives an unambiguous clique DAG.
\end{lemma}
\begin{proof}
The lists and the auxiliary graph are acyclic. A cycle through
a labeled node is impossible, since each connection advances
strictly in the vertex order.

Consider paths from the source that stop immediately upon emitting
$v_k$ and spell a given increasing word $v_1,\ldots,v_k$.
We prove by induction that there is exactly one such path if the
word is a clique and none otherwise. Moreover, for $k=1$ the last
node is the initial copy of $v_1$. For $k>1$ it is the copy reached
from the input group of $v_k$ containing $v_{k-1}$.

The source arcs give the base case. Suppose a prefix path exists
and we want to append $w>v_k$. The connection property requires
the edge $v_kw$. This edge fixes the output at $v_k$, the input
at $w$, and the unique path between them. For $k=1$ the whole
output list is available. For $k>1$ the required output is reachable
exactly when $M_{v_k}(v_{k-1},w)=1$. In either case there is only
one way to reach an available output along the list. These tests
are exactly the new edge tests at distances one and two. They
suffice by the X-property, and the input at $w$ fixes the new last
copy. A missing prefix path cannot acquire an extension.

From a labeled copy the only way to finish without another label
is the direct arc to the sink. The direct source-to-sink arc is
the only path for the empty word.
\end{proof}

\subsection{Constructing the connections}

Pad the order on the right with isolated vertices to a power of two
$N<2n$. Use these extra positions only for the decomposition.
Recursively bisect the order. We call two sibling intervals $L,R$
a \emph{cut} and write $s=|L|=|R|$. Each pair of distinct positions
crosses exactly one cut,
at the lowest common ancestor of the two positions.
For $x\in L$ let $f(x)$ be its first neighbor in $R$, and for $y\in R$
let $g(y)$ be its last neighbor in $L$, with default values $+\infty$
and $-\infty$, respectively. We call $f,g$ the cut arrays. As in
Cardinal and Yuditsky~\cite[Lemma~14]{CY25},
\begin{equation}\label{eq:cutadj}
 xy\in E(G)\quad\Longleftrightarrow\quad f(x)\le y\ \text{and}\ x\le g(y)
 \qquad (x\in L,\ y\in R).
\end{equation}
Indeed, equality in either test gives the edge directly, and strict
inequalities give $x<g(y)<f(x)<y$, so the two defining edges interleave.

\begin{lemma}\label{lem:cuts}
Given the cut arrays at all cuts, we can construct an unambiguous
clique DAG in $O(n\log n)$ time and space.
\end{lemma}

At each vertex, the opposite sibling intervals partition the positions
on either side, so we can group neighbors separately at each cut.
Within each group the corresponding rows or columns must agree in
the \emph{full} matrix.
For instance, a predecessor before $L$ may distinguish two neighbors
in $R$. The second rule of each type below handles such witnesses.

\paragraph{Extremal neighbors.}
Call a vertex active if it has a neighbor across this cut. For active
$y\in R$ and $x\in L$, the first neighbor of $y$ in $L$ and the last
neighbor of $x$ in $R$ are
\[
 a(y)=\min\{z\in L:f(z)\le y\},\qquad
 b(x)=\max\{w\in R:g(w)\ge x\}.
\]
For example, the minimum is at most $g(y)$, so~\eqref{eq:cutadj}
applies. Both functions are nonincreasing on their domains. Bucketing
the array values and scanning prefix minima and suffix maxima takes
$O(s)$ time. Let $r(z)$ be the last neighbor of $z$ to its right within
$L$, defaulting to $z$, and $l(w)$ the first neighbor of $w$ to its left
within $R$, defaulting to $w$. Compute these extrema for all intervals
bottom-up. In a merge, a left vertex inherits its last right neighbor
unless $b$ is defined, in which case it takes $b$. The first left
neighbor is obtained symmetrically. This costs $O(s)$ per merge.

\paragraph{The sweep.}
Visit the positions $y\in R$ in increasing order. Use an initially empty
array with keys $x\in L$. A write replaces the value of a key by a fresh
output node at that vertex. Initialize key $x$ at position $f(x)$ if
finite. At each active $y$, partition $[\min L,g(y)]$ into intervals
and query each interval with a fresh input node at $y$. A query connects
the current output nodes in the interval to its input node, once each.
By~\eqref{eq:cutadj} the nonempty keys in the queried range are exactly
the neighbors of $y$ in $L$.

Use the following four rules. A change at $(y,x)$ replaces the
output at key $x$ immediately before the queries at $y$. A split
after $p$ separates keys at most $p$ from keys at least $p+1$.
\begin{description}
\item[(C1)] For $z\in L$ with $x=r(z)>z$ and $f(x)<f(z)<+\infty$,
change key $x$ at position $f(z)$.
\item[(C2)] For every active $y<\max R$ in $R$, change key $a(y)$
at position $y+1$.
\item[(S1)] For $w\in R$ with $y=l(w)<w$ and
$-\infty<g(w)<g(y)$, split the range of $y$ after $g(w)$.
\item[(S2)] For every active $x>\min L$ in $L$, split the range
of $b(x)$ after $x-1$.
\end{description}
Both splits are internal to the queried range. For (S2) this follows
from $g(b(x))\ge x$. A change may occur at an inactive position,
which still processes its scheduled writes.

Discard duplicate changes at a key and position, and duplicate
splits at a position and boundary. At each position perform
initializations in increasing key order, changes in decreasing key
order, then queries from right to left. There are at most $s$
initializations and at most $s$ events of each of the four types.
Each active position starts with one query and each distinct split
adds one. Hence there are at most $3s$ writes and $3s$ queries.
Stable counting sorts on local indices give the stated orders and
remove duplicates in $O(s)$ time.

A write at $x$ defines an output group consisting of the neighbors
of $x$ encountered from this write up to, but excluding, the next
write at $x$. A query at $y$ defines an input group consisting of
the neighbors of $y$ in its interval. Either group can be empty.

\begin{lemma}\label{lem:sweepgroups}
At every cut the nonempty output groups consist of consecutive
successors with identical columns, and the nonempty input groups
of consecutive predecessors with identical rows. These equalities hold in the full matrices. If each query
receives exactly one path from each current output in its interval
and none from any other output, the sweeps together satisfy the
connection property.
\end{lemma}
\begin{proof}
\emph{Sweep invariant.}
Immediately before the queries at position $y$, key $x$ is nonempty
exactly when $f(x)\le y$. Its value then comes from its most recent
write. Initialization establishes this assertion. A change never
precedes initialization, since (C1) requires $f(x)<f(z)$ and (C2)
uses $f(a(y))\le y<y+1$. No operation erases a key. Thus the
neighbors assigned to a fixed write occur consecutively in the
neighbor list of $x$. Likewise each query interval picks out
consecutive neighbors of $y$.

\paragraph{Columns, including predecessors outside the cut.}
Suppose consecutive neighbors $y_1<y_2$ of $x$ in $R$ have
different columns in $M_x$. The suffix property gives a witness
$z<x$ with
\[
                 zx,zy_2\in E,\qquad zy_1\notin E .
\]
There is no $u$ with $x<u<y_1$ and $zu\in E$, since $zu$ and
$xy_1$ would force $zy_1$. Thus the first neighbor of $z$ after
$x$ lies in $(y_1,y_2]$.

If $z\in L$, the exclusion of $u$ gives $r(z)=x$ and
$f(x)\le y_1<f(z)\le y_2$. Rule (C1) changes key $x$ at $f(z)$.
If $z$ precedes $L$, no $u\in L$ with $u<x$ can see $y_1$.
Indeed, $z<u<x<y_1$ would let $zx$ and $uy_1$ force $zy_1$.
Since $x$ sees $y_1$, we have $a(y_1)=x$. Rule (C2) therefore
changes key $x$ at $y_1+1\le y_2$. Even if this position is
inactive, the change precedes the queries at $y_2$. In the example
of Section~\ref{sec:preview-empty}, $(z,x,y_1,y_2)=(3,6,7,8)$
and $a(7)=6$. In both cases a fresh write separates the two
neighbors. Hence all columns within a nonempty output group agree.

\paragraph{Rows and the direction of a split.}
Reverse the order and exchange the halves. Columns at $y$ become
rows of the original $M_y$. Using original indices, the reversed
sweep initializes key $y$ at $g(y)$ and proceeds towards smaller
indices. A change at $p$ assigns $p$ itself to the new group with
the smaller indices. The forward query must therefore split
\emph{after} $p$. The reflected (C1) changes $y=l(w)<w$ at
$g(w)$ when $-\infty<g(w)<g(y)$, giving (S1). The reflected (C2)
changes $b(x)$ at $x-1$, giving (S2). This proves equality of
full rows, including those tested against successors beyond $R$.

\paragraph{Connections.}
The queries at $y$ partition $[\min L,g(y)]$ for each active $y$.
By the invariant and~\eqref{eq:cutadj}, key $x$ contributes its
current output to exactly one query at $y$ if $xy$ is an edge,
and to none otherwise. The two groups are precisely those containing
$y$ and $x$, respectively. Each pair of vertices crosses just one
cut, and different cuts use disjoint auxiliary graphs. This proves
the connection property under the stated query guarantee.
\end{proof}

\subsection{A first algorithm using a segment tree}\label{sec:baseline}

At each cut maintain a segment tree on $L$. A leaf points to
its current output, or is null before initialization. An internal
node holds a pointer representing the disjoint union of the
outputs in its children. Ignore null children, use the sole
nonnull pointer if there is just one, and otherwise create a
fresh $\eps$-node with incoming arcs from both pointers.

A write changes the leaf pointer and rebuilds the pointers on its
path to the root, leaving all previously created DAG nodes intact.
For a query, add an arc from each nonnull pointer of its disjoint
canonical intervals to the fresh input. By induction on tree height,
each current output in a subtree has one path to its representative,
and all other outputs have none. Disjointness of the canonical
intervals gives the same guarantee at the input. Later writes
cannot add paths to that input, since arcs only enter fresh nodes.

Each operation takes $O(\log(2s))$ time and space. Summing
$O(s\log(2s))$ over cuts gives $O(n\log^2 n)$ per ordered graph.
The final assembly in the proof of Lemma~\ref{lem:cuts} is linear
in the network size plus $O(n\log n)$ for either implementation.
For a terrain the cut arrays also take $O(n\log^2 n)$ time if
we perform the $O(s)$ ray searches of Section~\ref{sec:one-ray}
individually at each cut. By Lemma~\ref{lem:projection} and a
longest path computation over each of the $n$ anchors, this gives
an $O(n^2\log^2 n)$ algorithm for the empty problem without using
Appendix~\ref{app:sweep} or batched searches.

\subsection{An offline network for interval queries}\label{sec:offline}

For any offline sequence of writes and interval queries, number
operations individually, even at a common sweep position. In a
time--key grid mark the key of each write and both endpoints of
each query at its time. For $s$ keys and at most $6s$ operations, pad the two axes to
the least power of two $H\ge6s$. A dyadic interval is obtained by
repeated bisection of $[H]$. Let $Q$ count the squares $T\times I$
that contain a mark, where $T,I$ are dyadic intervals of equal
length. Count all side lengths, including one.

\begin{lemma}[Offline interval queries]\label{lem:cliquesweep}
Given such a sequence on an initially empty array, one can build
a DAG in $O(s+Q)$ time and space. Each write creates a distinct
output node and replaces the previous value at its key. Each
query creates an input node with exactly one path to it from each
output current in its interval at query time, and none from any
other output.
\end{lemma}

The issue is how to share work across queries without changing a
past answer. A mutable forest indexes the current array. An immutable
DAG records the results. A nonnull forest entry points to a DAG node
representing a set of current outputs. We combine pointers only for
disjoint key ranges in the same array state. An arc always enters
a new node, so a query already answered can never gain a path.

\paragraph{Construction.}
First build a forest for each dyadic time interval $T$ from the
marks alone. Its roots correspond to the occupied squares with time
interval $T$. The gaps between marked keys may contain many values,
but none changes during $T$. Then traverse the time tree in depth-first
order, passing the current values to each child and incorporating
its writes on return. Leaves perform the operations.
Appendix~\ref{app:forest} gives both procedures and traces eight
operations across one split.

Write $r_T$ for the number of roots and $k_T$ for the number of
dyadic key intervals present in both child forests. Each split
costs $O(1+r_T+k_T)$, including DAG construction. The identities
\[
        \sum_T r_T=Q,\qquad
        \sum_{T:\,|T|>1} k_T\le Q
\]
give the stated bound. Together with Lemma~\ref{lem:sweepgroups},
the path guarantee gives the connections required by
Lemma~\ref{lem:onepath}.

\subsection{Bounding the total cost}

For an active vertex define its reach at a cut by
\[
 \rho(u)=
 \begin{cases}
 \max\{1,r(u)-u\} & u\in L,\\
 \max\{1,u-l(u)\} & u\in R .
 \end{cases}
\]
\begin{lemma}\label{lem:cliquesquares}
At a cut of side $s$ we have
$Q=O(s+\sum_{u\ \mathrm{active}}\log(s/\rho(u)))$.
\end{lemma}

A long edge constrains the order of nearby events. Suppose $z,z'\in L$ are active
and $z<z'<r(z)$. The edges $zr(z)$ and $z'f(z')$
force $zf(z')$. If $r(z')>r(z)$, the two internal edges would
force $zr(z')$, contradicting maximality. Thus
\[
                f(z)\le f(z'),\qquad r(z)\ge r(z').
\]
In a block of $c$ consecutive positions, restrict attention to
events generated by active vertices of reach at least $c$. Within
this subsequence the initialization keys are nondecreasing in time
and the keys $r(z)$ of changes generated by (C1) are nonincreasing.
The vertex generating a change may differ from the key it changes.
We impose no monotonicity on the intervening events. The count in
Appendix~\ref{app:squares} handles these events separately at each
scale and gives the reflected argument for query endpoints.

\begin{lemma}\label{lem:amort}
Over all cuts,
\[
 \sum_{(L,R)}\left(s+\sum_{u\ \mathrm{active}}\log\frac{s}{\rho(u)}\right)
 =O(n\log n).
\]
\end{lemma}
\begin{proof}
At each level the side lengths sum to $N/2$. For a fixed vertex $u$,
list the cuts where it is active on the left in increasing order of
side lengths $s_1<\cdots<s_k$. Write $\rho_i$ for its reach and $d_i$
for its distance to the first position of the right half. Assume
$k\ge1$. The entire $i$th cut lies in the next listed
left half, even across skipped levels, because both cuts are
ancestors of the leaf $u$ and the larger one places $u$ on the left.
The crossing edge at $u$ in the smaller cut is now internal and
has length at least $d_i$. Thus $\rho_{i+1}\ge d_i$. Hence
\[
 \sum_{i=1}^k\log\frac{s_i}{\rho_i}
 \le \log s_1+\sum_{i=1}^{k-1}\log\frac{s_{i+1}}{d_i}
 =\log s_k+\sum_{i=1}^{k-1}\log\frac{s_i}{d_i}.
\]
The first term costs at most $\log N$ per vertex. For the remaining
terms, sum first over levels, then over cuts at that level, and then
over vertices in the left half of each cut. Fix one such cut $L,R$.
A vertex $u$ charged here contributes $\log(s/(\min R-u))$.
Enlarging to all $u\in L$ can only increase the sum. Within this
one half the distances $\min R-u$ run through $1,\ldots,s$ exactly
once. Thus the charge is at most
\[
 \sum_{d=1}^{s}\log_2(s/d)
 \le \int_0^s\log_2(s/x)\,dx=s/\ln 2 .
\]
The cuts at one level contribute at most $N/(2\ln 2)$.
Summing over the levels and reflecting the argument for right
halves proves the lemma.
\end{proof}

\begin{proof}[Proof of Lemma~\ref{lem:cuts}]
Lemmas~\ref{lem:cliquesweep}--\ref{lem:amort} bound all sweeps
by $O(n\log n)$. The query guarantee in Lemma~\ref{lem:cliquesweep}
gives all three properties in Lemma~\ref{lem:sweepgroups}.
Some extra splits may produce empty groups. In each sweep propagate
one reachable output forward and one reachable input backward in
topological order. Delete nodes outside output-to-input paths.
For an input at $y$ the propagated output identifies a predecessor
$x$, and for an output at $x$ the propagated input identifies a
successor $y$. Thus each surviving group has a representative
without enumerating its members.
At each vertex keep its outputs in write order and reverse its
right-to-left list of queries to obtain its inputs in order.
Concatenate these lists by the order of the opposite sibling intervals.
This takes linear time in the number of groups and vertex-cut incidences.

With zero-based indices the highest differing bit locates the unique
cut of a pair by taking the bitwise exclusive or of their indices.
The bit position gives the level. The common higher bits of the
two original indices give the block number. A table of highest set bits of size $O(N)$ and
\eqref{eq:cutadj} give constant-time adjacency tests. At each vertex
the first compatible output moves only forward as input groups advance.
Thus one scan using representatives builds the local lists in
time linear in their total size plus $O(n)$. Lemma~\ref{lem:onepath}
now gives exactly one path for each clique.
\end{proof}

Given $m$ explicit edges we can fill the cut arrays in
$O(m+n\log n)$ time, since each edge updates two entries at its unique
cut. This proves the explicit graph bound of Theorem~\ref{thm:clique}.

\section{Finding a largest empty convex polygon}\label{sec:terrain}

For each leftmost vertex, Lemma~\ref{lem:projection} gives a terrain
on at most $n-1$ points with possibly $\Theta(n^2)$ visibility edges.
Listing them over all choices can take cubic time. By
Lemma~\ref{lem:cuts} it suffices to compute $f$ and $g$ at all cuts,
which we do in $O(n\log n)$ time per terrain.

\subsection{The first visible vertex across a cut}\label{sec:one-ray}

Write the terrain vertices as $(X_i,Y_i)$ in increasing order of $X_i$.
Leave the padded positions of $[N]$ empty. We describe how to find $f$
for each cut $L,R$. Reflecting the horizontal coordinates and reversing
the entire padded order gives $g$ by the same algorithm.

Starting at a vertex $z$ and looking to the right, we see a vertex
exactly when its slope from $z$ exceeds all slopes to the intervening
vertices. Thus the last visible successor of $z$ within a block
containing $z$ maximizes the slope among all successors in the block.
We can find this successor for every $z$ in the block by a single
right-to-left scan. Maintain the upper hull of the points already
scanned. When inserting $z$, remove the leftmost hull vertex while
the next one gives a larger slope from $z$. The first surviving
vertex, if any, is the upper tangent contact. Each point is inserted
and removed at most once. Doing this for every dyadic block takes
$O(N\log N)$ time.

For $z\in L$, its last visible successor in $L\cup R$ belongs to $R$
if and only if $z$ is active. Set $f(z)=+\infty$ for inactive vertices.
For an active vertex with no successor in $L$, return the first real
vertex of $R$. Otherwise draw the ray from $z$ through $r(z)$, its
last visible successor in $L$. The first vertex in $R$ strictly above
the ray gives the next increase in slope, and hence is $f(z)$.
We call this vertex the \emph{first hit} of the ray in $R$.
Every ray we query has a hit.

\paragraph{Searching one block.}
For a dyadic block $J$, define
\[
                    F_J(\lambda)=\max_{i\in J}(Y_i-\lambda X_i),
\]
using only real vertices and setting the maximum to $-\infty$ for
an empty block. A ray on the line $Y=\lambda X+c$ starting to the
left of $J$ has a hit in $J$ exactly when $F_J(\lambda)>c$. The
maximizing vertex changes only at slopes of upper hull edges of $J$.

General position makes slopes from a fixed vertex distinct, but
edges with disjoint endpoints can be parallel. At $J$ store the
sorted list of \emph{distinct} upper hull edge slopes from $J$
and all its descendants. This list has length $O(|J|)$.
Indeed, the upper hull of a parent consists of a prefix of the left
hull and a suffix of the right hull, joined by at most one new edge.
Each internal node in the subtree thus contributes at most one new
slope.

The rank of $\lambda$ in a list counts entries at most $\lambda$.
For each rank store the corresponding ranks in both child lists and a
vertex attaining $F_J(\lambda)$. At rank zero use the rightmost vertex.
At a positive rank use the leftmost maximizer at the slope of that
rank. It remains a maximizer up to the next slope, since vertices with
smaller $X_i$ have larger derivative $-X_i$. Empty blocks need only a
sentinel. We obtain these tables in $O(|J|)$ time per block by merging
the child lists and scanning the upper hull. The total time and space
are $O(N\log N)$.

After one binary search at $J$, we can descend the tree in
constant time per level by looking up the child ranks. Go to the left child
whenever it has a hit and to the right child otherwise. Thus either
testing for a hit or finding the first one takes $O(\log(2|J|))$ time.

\subsection{Searching many rays at once}

We save a logarithmic factor by grouping rays whose answers occur in order.

\begin{lemma}\label{lem:raybatch}
Let $1\le m\le s$. Suppose $m$ rightward rays start strictly to
the left of a dyadic block of length $s$. Each has a hit in the
block, and their first hits there are nondecreasing in the given
ray order. With the tables of Section~\ref{sec:one-ray} we can
find all first hits in
$O(m(1+\log(s/m)))$ time.
\end{lemma}

\begin{proof}
Initially assign all rays to the given block. The rays assigned to a
block form a contiguous subarray. Every ray starts to the left of this block. It has a hit in the
left child exactly when its first hit in the block is in that
child. Such rays form a prefix. Find the end of the prefix by binary search using the
test above. Pass the two subarrays to the children by their endpoints.

Let $K$ be the largest power of two at most $m$. Stop subdividing
when there are $K$ blocks. At a preceding level with $k$ blocks, a
nonempty subarray of length $d$ costs
$O(\log(1+d)\log(2s/k))$ time. By concavity the level costs
$O(k\log(1+m/k)\log(2s/k))$ time. Writing $k=K/2^j$ and using
$K\le m<2K$, the sum is bounded by a constant times
\[
 m\sum_{j\ge 0}2^{-j}(1+j)(1+\log(s/m)+j)
 =O(m(1+\log(s/m))).
\]
Finish each search separately within its block of length $s/K$.
This takes $O(m\log(2s/K))$ time in total.
\end{proof}

\paragraph{Forming the groups.}
At a cut of side $s$, assign each active $z\in L$ requiring a ray to
a class $h$ and to the dyadic subblock of $L$ of width $w$ containing
$z$, where
\[
        h=\left\lceil\log_2\frac{s}{\rho(z)}\right\rceil,
        \qquad w=s/2^h .
\]
There are $2^h$ possible groups for class $h$, fewer than $2s$ over
all classes. A table of integer logarithms and a scan in increasing
order of $z$ form the groups in $O(s)$ time.

If $z<z'$ belong to one group, then $z'-z<w\le\rho(z)$, so
$z<z'<r(z)<f(z')$. The edges $zr(z)$ and $z'f(z')$ force $zf(z')$
by the X-property. Thus $f(z)\le f(z')$, as required by
Lemma~\ref{lem:raybatch}.

\begin{proof}[Proof of the terrain bound in Theorem~\ref{thm:clique}]
For a group of size $m$ in class $h$, we have
\[
 m\log_2(s/m)
 \le 2hm+m\log_2\left(1+\frac{s}{4^h m}\right)
 \le 2hm+\frac{s}{4^h\ln 2}.
\]
The last terms sum to $O(s)$ since class $h$ has at most $2^h$
groups. Each ray contributes $O(1+h)$ to the remaining terms. Thus
the time for the two arrays at this cut is
\[
            O\left(s+\sum_{z\ \mathrm{active}}\log\frac{s}{\rho(z)}\right).
\]
Summing over the cuts gives $O(N\log N)$ by Lemma~\ref{lem:amort}.
The hulls and the construction of Lemma~\ref{lem:cuts} fit in
the same time and space.
\end{proof}

\subsection{From paths to polygons}\label{sec:terrain-arithmetic}

\begin{proof}[Proof of Theorem~\ref{thm:empty}]
Fix the leftmost vertex $p$. Project the points to its right, sort
them by their new horizontal coordinates, and build the clique DAG.
Replace terrain labels by the original points. We want a clique with
at least two vertices. Keep three copies of each node, recording the
number of nonempty labels read so far, capped at two. Each arc updates
the count according to its destination. Start at count zero and accept
only at count two. Prepend a node labeled $p$. By
Lemma~\ref{lem:projection} each accepted word gives an empty convex
polygon and each such polygon with leftmost vertex $p$ occurs once.

In parallel between common terminals the graphs have total size
$O(n^2\log n)$. The first letter identifies the branch. Requiring
exactly five labels after $p$ instead gives all hexagons, with a
constant number of copies per node. This proves the upper bounds
in the first row of Theorem~\ref{thm:representation}.

For optimization give each letter weight one and each $\eps$-node
weight zero. Find a longest path in topological order, using predecessor
pointers for reconstruction. Keep the best polygon over all anchors,
discarding each graph before building the next. Sorting, construction
and optimization take $O(n\log n)$ time and space per anchor, giving
the stated time and working space. Lemma~\ref{lem:words} verifies
the word RAM implementation.
\end{proof}

\subsection{From eight terrain vertices to a longest path}\label{sec:trace}
We trace the seven cuts of the terrain in Section~\ref{sec:preview-empty}.
Its heights are $(-2,20,0,-7,-8,2,0,6)$ in order of abscissae
$1,\ldots,8$. Compute $f$ by first hits and $g$ by reflection. For instance, at
the top cut the ray from $3$ through $4$ has height $-14$ at $5$,
below $-8$, so $f(3)=5$. Write $W_x$ for initialization, $C_x$
for a change and $[i,j]$ for a query. After each query we list
the keys contributing their current writes, concatenating digits.
Write $\varnothing$ for no contribution. Each cut starts afresh.
\begin{center}\small
\setlength{\tabcolsep}{4pt}
\begin{tabular}{@{}lllcll@{}}
\toprule
$L\mid R$ & $f$ & $g$ & $y$ & Writes & Queries and contributing keys\\
\midrule
$x\mid x{+}1$ & $x+1$ & $x$ & $x+1$ & $W_x$ & $[x,x]\to x$\\
\midrule
$12\mid34$ & $(\infty,3)$ & $(2,2)$ & 3 & $W_2$ & $[1,2]\to 2$\\
 & & & 4 & $C_2$ & $[2,2]\to2,\ [1,1]\to\varnothing$\\
$56\mid78$ & $(\infty,7)$ & $(6,6)$ & 7 & $W_6$ & $[5,6]\to 6$\\
 & & & 8 & $C_6$ & $[6,6]\to6,\ [5,5]\to\varnothing$\\
\midrule
$1234\mid5678$ & $(\infty,5,5,5)$ & $(4,4,2,3)$ & 5 & $W_2,W_3,W_4$ & $[1,4]\to234$\\
 & & & 6 & $C_2$ & $[4,4]\to4,\ [3,3]\to3,\ [1,2]\to2$\\
 & & & 7 & $C_2$ & $[1,2]\to2$\\
 & & & 8 & $C_2$ & $[3,3]\to3,\ [2,2]\to2,\ [1,1]\to\varnothing$\\
\bottomrule
\end{tabular}
\end{center}
The first row stands for $x=1,3,5,7$. Only (C2) triggers changes here.
At the top cut, (S1) splits the query at $6$ after $2$ and $3$.
Rule (S2) repeats the split after $3$ and supplies all other splits.
Here $Q=37$ at the top cut, $13$ at each cut of side two and
$5$ at each cut of side one.

Each query yields one input group. Each write groups the positions
whose queries receive that write. Discard the three empty
queries, reverse the query order at each position and concatenate
in the order of the opposite siblings. Deleting an empty group removes no predecessor or successor, so the remaining order and all compatibility tests are unchanged. Bars separate groups. The last row gives the
first compatible output index for each input, starting at one,
with a dash for no choice.
\begin{center}\small
\begin{tabular*}{\linewidth}{@{\extracolsep{\fill}}lcccccccc@{}}
\toprule
$v$ & 1 & 2 & 3 & 4 & 5 & 6 & 7 & 8\\
\midrule
Inputs & & $1$ & $2$ & $2\mid3$ & $234$ & $2\mid3\mid4\mid5$ & $2\mid6$ & $2\mid3\mid6\mid7$\\
Outputs & $2$ & $3\mid4\mid5\mid6\mid7\mid8$ & $4\mid568$ & $56$ & $6$ & $7\mid8$ & $8$ & \\
First & & -- & 1 & $1,1$ & 1 & $1,2,{-},{-}$ & $1,1$ & $-,{-},{-},{-}$\\
\bottomrule
\end{tabular*}
\end{center}
For instance, the output $568$ at $3$ reaches the input $234$ at $5$
and the singleton input $3$ at both $6$ and $8$. The lists of keys
above are only for inspection. The algorithm uses one representative
per group. At $6$ the input $3$ enters the output list at its second
position, so $3,6,8$ has a unique path and $3,6,7$ has none.
In particular, the write $W_6$ at $7$ and the later write $C_6$
at $8$ lead to distinct inputs. The latter cannot change the paths
into the earlier query (Lemma~\ref{lem:cliquesweep}).

Starting at the initial copy of $2$, take outputs $3,4,56,6$
at vertices $2,3,4,5$, respectively. From $56$ choose the query
at $5$. The input $5$ at $6$ forces a stop. The largest numbers
of labels on paths ending at the eight vertices are
$(1,2,2,3,4,5,3,4)$, so the path spelling $2,3,4,5,6$ is optimal.
As a check, counting paths by length
gives $1,8,17,16,7,1$ for lengths zero through five. The longest path is unique.

To recover a planar instance, add $10+i/10$ to the height at $i$.
The new heights $Z_i$ are positive and distinct, and adding an
affine function preserves visibility. With anchor $p=(0,0)$, take
$q_i=(1/Z_i,i/Z_i)$. Projection~\eqref{eq:project} gives exactly
$(i,Z_i)$. Hence $p,q_2,q_3,q_4,q_5,q_6$ is a largest empty convex
polygon with this anchor.

\section{A cubic lower bound for representing all polygons}\label{sec:cubic}

For ordinary polygons a fixed anchor still leaves an increasing chain
by Lemma~\ref{lem:projection}. Its consecutive vertices need no longer
see one another. We show why representing all such chains costs more
than finding a longest one.

\subsection{A quadratic representation for one anchor}

Sort the projected points in horizontal order. For each $i<j$ make a node
$(i,j)$ labeled $j$, meaning that the last edge is $ij$. From this
node we may stop or go to any $(j,k)$ with $k>j$ and
$\sg(j,k)>\sg(i,j)$, where slopes are taken after projection.

There could be cubically many such transitions for this one anchor.
For each $j$, sort the outgoing edges by slope and make a forward
list of $\eps$-nodes, with one exit to $(j,k)$ per entry. Enter
this list at the first slope strictly larger than the incoming one,
if there is one. Each permitted exit is now reached in just one way.
After the anchor, the first selected point has a separate copy that
enters its full list and cannot stop. The resulting DAG has size
$O(n^2)$ and represents every polygon for this anchor once.
Taking the union over anchors gives size $O(n^3)$. A counter
restricts either graph to six vertices at constant extra cost
per node and arc.

\subsection{Why the middle vertex needs many copies}

A node at a middle vertex may have to distinguish two independent
indices, one governing the next point and one the closing turn.

\begin{lemma}\label{lem:cubic}
On some $n$-point sets in general position, every path representation
of the convex hexagons in canonical order has $\Omega(n^3)$ labeled
nodes. The bound is $\Omega(n^2)$ for one prescribed anchor.
\end{lemma}

\begin{proof}
Take $m$ points of each of five types $S,A,B,C,D$, and a single
point $E$. For $u,r,j,t,v\in[m]$ and sufficiently large $H$, put
\[
\begin{array}{lll}
 S_u=(0,H+2u), & D_v=(2,H+v+1/2), & E=(4,H),\\
 A_r=(1,r),    & B_j=(2,j/(8m)),  & C_t=(3,1/2-t).
\end{array}
\]
Consider the word
\begin{equation}\label{eq:hex}
                      S_u,\ A_r,\ B_j,\ C_t,\ E,\ D_v .
\end{equation}
We claim that it is a counterclockwise convex hexagon if and only if
\begin{equation}\label{eq:two-tests}
                           r\ge t,\qquad v\ge u .
\end{equation}
To see why only two tests matter, divide the vertical coordinates
by $H$ and let $H$ tend to infinity. The three points $A,B,C$ lie
on the bottom side of the limiting polygon, and $E,D,S$ on the
top side. Every other cyclic triple has strictly positive orientation
in the limit, and hence for all sufficiently large $H$. In the
original coordinates the two remaining determinants are
\begin{align*}
 \ori(A_r,B_j,C_t)&=r-t+\tfrac12-\tfrac{j}{4m},\\
 \ori(E,D_v,S_u)&=4(v-u+\tfrac12).
\end{align*}
Their signs give precisely~\eqref{eq:two-tests}. All signs used
here are strict. A sufficiently small perturbation makes all
horizontal coordinates distinct and removes all collinearities,
while preserving these signs and the leftmost vertex of each word.

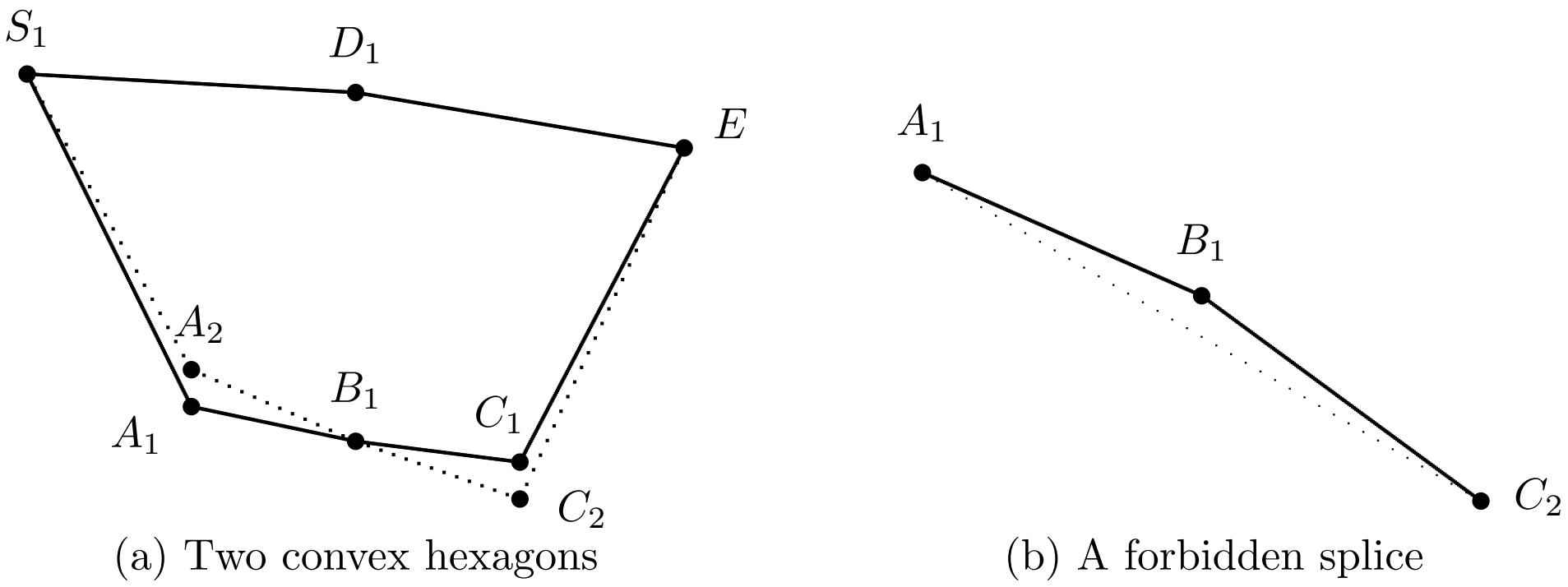
\begin{figure}[ht]
\centering
\setlength{\unitlength}{0.94pt}
\begin{picture}(406,146)(0,-12)
\small
% Left panel. Exact coordinates for m=2, H=8, scaled by (40,9).
\linethickness{0.78pt}
\qbezier(16,112)(56,109.75)(96,107.5)
\qbezier(96,107.5)(136,100.75)(176,94)
\qbezier(16,112)(36,71.5)(56,31)
\qbezier(56,31)(76,26.78)(96,22.56)
\qbezier(96,22.56)(116,20.03)(136,17.5)
\qbezier(136,17.5)(156,55.75)(176,94)
\qbezier[21](16,112)(36,76)(56,40)
\qbezier[13](56,40)(76,31.28)(96,22.56)
\qbezier[13](96,22.56)(116,15.53)(136,8.5)
\qbezier[24](136,8.5)(156,51.25)(176,94)
\put(16,112){\circle*{4}}\put(96,107.5){\circle*{4}}
\put(176,94){\circle*{4}}\put(56,31){\circle*{4}}
\put(56,40){\circle*{4}}\put(96,22.56){\circle*{4}}
\put(136,17.5){\circle*{4}}\put(136,8.5){\circle*{4}}
\put(16,123){\makebox(0,0){$S_1$}}
\put(96,119){\makebox(0,0){$D_1$}}
\put(183,100){\makebox(0,0)[l]{$E$}}
\put(49,24){\makebox(0,0)[r]{$A_1$}}
\put(58,51){\makebox(0,0){$A_2$}}
\put(96,35){\makebox(0,0){$B_1$}}
\put(131,29){\makebox(0,0){$C_1$}}
\put(145,6){\makebox(0,0)[l]{$C_2$}}
\put(96,-6){\makebox(0,0){(a) Two convex hexagons}}
% Right panel. The invalid splice, magnified vertically.
\qbezier(234,88)(268,73)(302,58)
\qbezier(302,58)(336,33)(370,8)
\linethickness{0.45pt}
\qbezier[38](234,88)(302,48)(370,8)
\put(234,88){\circle*{4}}\put(302,58){\circle*{4}}\put(370,8){\circle*{4}}
\put(234,100){\makebox(0,0){$A_1$}}
\put(302,71){\makebox(0,0){$B_1$}}
\put(378,9){\makebox(0,0)[l]{$C_2$}}
\put(305,-6){\makebox(0,0){(b) A forbidden splice}}
\end{picture}
\caption{The paths in (a) cannot share the node labeled $B_1$.
The prefix through $A_1$ and the suffix through $C_2$ would give
(b), where $B_1$ lies above the chord $A_1C_2$. The other splice,
through $A_2$ and $C_1$, is feasible.}
\label{fig:splice}
\end{figure}

Now take the $m^3$ words in which both inequalities are tight,
\[
                     S_u,\ A_r,\ B_j,\ C_r,\ E,\ D_u .
\]
Choose one accepting path for each of these words, even if there
are many. Suppose two chosen paths use the same node labeled $B_j$.
For indices $(u,r)$ and $(u',r')$, Lemma~\ref{lem:splice} gives
both mixed words
\[
 S_u,A_r,B_j,C_{r'},E,D_{u'}\qquad\text{and}\qquad
 S_{u'},A_{r'},B_j,C_r,E,D_u .
\]
Applying~\eqref{eq:two-tests} to these two words gives
\[
             r\ge r',\quad u'\ge u,\qquad r'\ge r,\quad u\ge u'.
\]
Thus $r=r'$ and $u=u'$. For each of the $m$ choices of $j$ we need
$m^2$ distinct nodes labeled $B_j$. Even for one fixed $u$, we need
$m$ such nodes for each $j$. As there are $5m+1$ points, this gives
both bounds. We may add a constant number of points to reach any
sufficiently large input size.
\end{proof}

The forbidden splices still have six letters, so the same proof
applies to graphs representing all sizes. This proves the ordinary
bounds in Theorem~\ref{thm:representation}. A different example in
Appendix~\ref{app:order} forces cubic size even if each six-element
set can be listed in any order.

\subsection{Which prefixes can we discard?}\label{sec:discard}

In Figure~\ref{fig:splice}(a) the paths cannot share a node at
$B_1$ because the splice in (b) is forbidden. Yet the prefix through
$A_2$ admits both suffixes and can replace the one through $A_1$
without losing length.

In the original coordinates the two boundaries of~\eqref{eq:hex},
read from left to right, are
\[
 \underbrace{S_u,A_r,B_j,C_t,E}_{\text{lower chain}}
 \qquad\text{and}\qquad
 \underbrace{S_u,D_v,E}_{\text{upper chain}} .
\]
Fix $u$ and $j$. Before perturbation the last slope of the prefix
ending at $B_j$ is
\[
                       \sg(A_r,B_j)=j/(8m)-r .
\]
Increasing $r$ decreases this slope and preserves the turn at
$A_r$. Thus \emph{every} increasing continuation from $B_j$ still
works. The closing condition $v\ge u$ involves only the unchanged
upper chain. These strict slope comparisons survive a sufficiently
small perturbation.

\section{Replacing part of a convex chain}\label{sec:algorithm}

Sharing a node requires both exchanges. To preserve one optimum
we need only a feasible replacement of the same length. Keeping
the prefix of smallest last slope for each start, length and endpoint
still leaves $n$ possible starts, $n$ lengths and $n$ endpoints.
We show how to restart inside a chain without losing the turn at
the new start. Section~\ref{sec:time} uses this freedom to reduce
the number of starts.

The projection~\eqref{eq:project} depends on the anchor. To compare
chains from different starts we use only the shear of
Section~\ref{sec:reduction}, applied once. From now on the input
may contain collinear points.

\subsection{Two chains and a supporting line}\label{sec:chains}

\begin{lemma}\label{lem:join}
An increasing chain and a decreasing chain with the same endpoints
and lengths $a$ and $b$, where $a+b\ge 3$, form a convex polygon with
$a+b$ vertices. Conversely, every polygon in convex position splits
into two such chains at its leftmost and rightmost vertices.
\end{lemma}

\begin{proof}
The slope of a chord of a chain is a weighted average of the slopes
of its edges between the two endpoints, with the horizontal lengths
as weights. Thus every internal vertex of the increasing chain lies
strictly below the common chord, and every internal vertex of the
decreasing chain lies strictly above it. The two chains meet only at
their endpoints. Any segment joining two points in the region between the chains
stays above the lower chain by convexity and below the upper chain
by concavity. Thus the region is convex.
Every internal vertex is a strict turn, and the endpoints are the
unique horizontal extremes. The converse follows by following the
lower and upper boundaries from left to right.
\end{proof}

When replacing part of the lower chain from an internal vertex $p$
to a later vertex $q$, we may decrease the last slope at $q$. At
$p$ the new first slope must exceed the incoming slope. Choose
$\theta$ strictly between the two original slopes at $p$ and
require the first slope out of $p$ to exceed $\theta$. The line of
slope $\theta$ through $p$ also supports the polygon, letting us
recover it from an internal vertex. At the left endpoint there is
no incoming edge and hence no restriction.

\paragraph{Marks.}
Sort the distinct slopes of pairs of points of $P$. In each gap
between consecutive slopes choose their midpoint. A \emph{finite mark}
$(p,\theta)$ consists of a point $p\in P$ and one of these midpoints.
It \emph{hits} an increasing chain at an internal vertex $p$ with
neighbors $u,v$ if
\begin{equation}\label{eq:hit}
              \sg(u,p)<\theta<\sg(p,v).
\end{equation}
We also use $(p,-\infty)$ as an \emph{initial mark}. It hits just the
chains starting at $p$. The slope list takes $O(n^2\log n)$ time
to construct. The list for the reflected point set follows by
reversing the order and negating the slopes.

\begin{lemma}\label{lem:support}
If $(p,\theta)$ hits the lower chain of a convex polygon, then $p$ is
its unique leftmost vertex in the coordinates
\begin{equation}\label{eq:frame}
                    X=y-\theta x,\qquad Y=-x
\end{equation}
for finite $\theta$, and in the original coordinates for
$\theta=-\infty$. In either case all points of $P$ have distinct
horizontal coordinates in this frame.
\end{lemma}

\begin{proof}
For finite $\theta$, every edge preceding $p$ on the lower chain
has slope less than $\theta$, and every edge following $p$ has slope
greater than $\theta$. Hence $y-\theta x$ decreases strictly up to $p$
and increases strictly afterwards. The line of slope $\theta$ through
$p$ is strictly below both endpoints, and therefore below their
chord and the upper chain. No two points of $P$ have the same value
of $y-\theta x$, by the choice of $\theta$. The assertion for an
initial mark follows from its definition.
\end{proof}

\subsection{One chain for each endpoint}\label{sec:operations}

Fix a mark $(p,\theta)$. For $\ell\ge 1$, let $T_\ell(q)$ be the
smallest last slope of an increasing chain of exactly $\ell$ edges
from $p$ to $q$ whose first slope is greater than $\theta$. Set
$T_\ell(q)=+\infty$ if there is no such chain. Initialize
$T_0(p)=\theta$ and $T_0(q)=+\infty$ for $q\ne p$. Then
\begin{equation}\label{eq:dp}
 T_{\ell+1}(q)=
 \min\bigl\{\sg(u,q)\mid x_u<x_q,\ T_\ell(u)<\sg(u,q)\bigr\},
\end{equation}
where the minimum of the empty set is $+\infty$.
For every finite entry in a positive layer, store a minimizing
predecessor, resolving ties deterministically. Following these
pointers recovers a chain in reverse order.

For $\ell=0$, the condition in~\eqref{eq:dp} enforces the given
lower bound on the first slope. For $\ell\ge 1$, suppose the
entries of $T_\ell$ are correct. An edge $uq$ can follow some
feasible chain of $\ell$ edges to $u$ if and only if it can
follow one attaining $T_\ell(u)$. Indeed, replacing the prefix
by this chain can only decrease its last slope. Minimizing over
$u$ gives~\eqref{eq:dp} and proves the claim by induction.

\begin{lemma}\label{lem:layer}
Given the layer $T_\ell$ of~\eqref{eq:dp}, one can compute $T_{\ell+1}$ and a minimizing
predecessor for each finite entry in $O(n\log n)$ time.
\end{lemma}

We prove Lemma~\ref{lem:layer} in Section~\ref{sec:layer}. First
we show how to use the chain it computes. The argument also applies
when we run the recurrence on a subset containing the part to be
replaced.

\paragraph{Extending a mark.}
In the fixed coordinates of the run, compute $T_h$ from $(p,\theta)$.
For each reachable $q$, save just one chain attaining $T_h(q)$,
the \emph{chosen chain} from $(p,\theta)$ to $q$.

\begin{lemma}\label{lem:replace}
Suppose $(p,\theta)$ hits an increasing chain $C$ and $q$ is the
vertex $h$ edges after $p$ on $C$. Replacing the part from $p$ to
$q$ by the chosen chain gives an increasing chain of the same
length with the same endpoints.
\end{lemma}

\begin{figure}[ht]
\centering
\setlength{\unitlength}{1pt}
\begin{picture}(356,109)(0,-7)
\small
% The portions of the original chain outside the replaced part.
\linethickness{0.7pt}
\qbezier(56,102)(69,78)(82,54)
\qbezier(274,54)(287,78)(300,102)
% The original four edges, dotted.
\qbezier[20](82,54)(106,37)(130,20)
\qbezier[17](130,20)(154,14)(178,8)
\qbezier[17](178,8)(202,14)(226,20)
\qbezier[20](226,20)(250,37)(274,54)
\put(130,20){\circle*{3.6}}\put(178,8){\circle*{3.6}}\put(226,20){\circle*{3.6}}
% The chosen four edges, solid.
\linethickness{0.9pt}
\qbezier(82,54)(104,43)(126,32)
\qbezier(126,32)(153,28)(180,24)
\qbezier(180,24)(201,28)(222,32)
\qbezier(222,32)(248,43)(274,54)
\put(126,32){\circle*{4}}\put(180,24){\circle*{4}}\put(222,32){\circle*{4}}
% A line strictly between the two original edge slopes at p.
\linethickness{0.35pt}
\qbezier(42,99)(82,54)(122,9)
\put(56,102){\circle*{4}}\put(300,102){\circle*{4}}
\put(82,54){\circle*{5}}\put(274,54){\circle*{5}}
\put(87,61){\makebox(0,0)[l]{$p$}}
\put(269,61){\makebox(0,0)[r]{$q$}}
\put(178,42){\makebox(0,0){chosen chain}}
\put(178,-2){\makebox(0,0){old chain}}
\put(113,8){\makebox(0,0)[r]{slope $\theta$}}
\end{picture}
\caption{Replacing $h=4$ edges after a mark at $p$. The first slope
may change in either direction as long as it exceeds $\theta$.
The last slope can only decrease or stay the same.}
\label{fig:replace}
\end{figure}
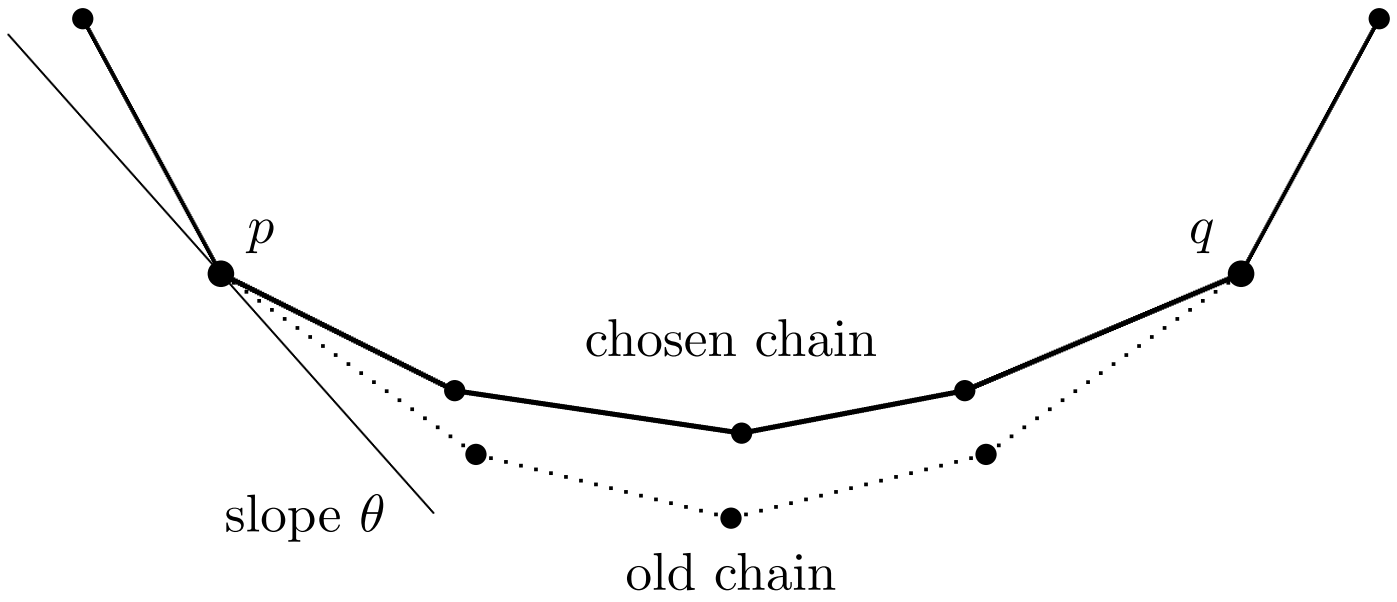

\begin{proof}
The old part is feasible for $T_h(q)$. At $p$, the new first slope
is larger than $\theta$, which is larger than the incoming slope if
there is one. At $q$, the new last slope is at most the old last
slope, so it is smaller than the next slope if there is one.
All internal vertices of the replacement lie strictly between
$p$ and $q$ in $x$-order, so none occurs on the retained prefix
or suffix. See Figure~\ref{fig:replace}.
\end{proof}

\subsection{Computing a layer by a line sweep}\label{sec:layer}

\begin{proof}[Proof of Lemma~\ref{lem:layer}]
Work in any frame with distinct horizontal coordinates. This
includes the sheared input and the test frames of
Lemma~\ref{lem:support}. Write $\theta=T_0(p)$, possibly $-\infty$. For $\ell=0$, scan
the points to the right of $p$ and take precisely the edges of
slope greater than $\theta$.
For a positive layer, one threshold controls both roles of a point
as a potential predecessor and as a target.

\paragraph{When a target enters.}
For $\ell\ge1$ write $a_u=T_\ell(u)$. Any edge $uq$ feasible
in~\eqref{eq:dp} satisfies
\begin{equation}\label{eq:active}
                     \max(a_u,a_q)<\sg(u,q).
\end{equation}
Indeed, append $q$ to a witnessing prefix ending at $u$, then delete
$u$. The replacement chord has slope strictly between the two slopes
it replaces. This gives an $\ell$-edge increasing chain to $q$ with smaller last
slope than $\sg(u,q)$. Its first slope still exceeds $\theta$, including
when $\ell=1$.

\paragraph{When a point leaves.}
Sweep the lines $Y_u(\lambda)=y_u-\lambda x_u$ in increasing
$\lambda$. Activate a line just after $\lambda=a_u$, never if
$a_u=+\infty$. Two lines meet at their pair slope. At a meeting of
two or more active lines keep the one with smallest horizontal
coordinate, say $v$. Give all other participants $u$ the answer
$T_{\ell+1}(u)=\lambda$ and predecessor $v$, then remove them permanently from the
current sweep.

Every answer is feasible, since $x_v<x_u$ and $a_v<\sg(v,u)=\lambda$.
Suppose a removed $u$ could serve as a tail at a later meeting
with $q$ to its right. By chord averaging,
\[
                 a_v<\sg(v,u)<\sg(v,q)<\sg(u,q).
\]
Thus $u$ cannot minimize at that event, even if $v$ has since been
removed. Now fix a finite minimum in~\eqref{eq:dp}. Its minimizing
tail and target were both activated strictly before their meeting
by~\eqref{eq:active}. The tail could not have been removed earlier,
and an earlier removal of the target would already give a smaller
feasible answer. Their meeting therefore assigns the minimum to the
target, possibly using a different tail in the same group. All
unanswered targets have value $+\infty$.

\paragraph{Processing one parameter.}
Store the active lines in a balanced tree $B$ in vertical order
from bottom to top. An event in a min-heap $P$ records a pair of
neighbors and their meeting parameter. Use a new identifier each
time an adjacency is scheduled. When the adjacency disappears,
invalidate its identifier, even if the same pair may become
adjacent again. Keep this identifier with the adjacency in $B$.
The operation \textsc{Next}$(P)$ pops invalid entries from the top
until it finds a current one, and returns its parameter or $+\infty$
if none remains. Access to a line record survives its deletion
from the tree, with its active flag cleared.

\smallskip
\noindent\begin{minipage}{\linewidth}
\textbf{Event order.} At $\lambda$, finish \emph{all} meetings before
activating any line with $a_u=\lambda$. Such a line is eligible only
strictly after $\lambda$.

\begin{quote}\small
\textsc{Layer}$(T_\ell)$ \quad $(\ell\ge 1)$\par
\quad Set all answers to $+\infty$ and all predecessors to null. Start with $B,P$ empty.\par
\quad Sort the finite activation parameters $a_u$ into a list $A$ with their lines.\par
\quad While $\lambda=\min\{\min A,\textsc{Next}(P)\}$ is finite, taking $\min\varnothing=+\infty$,\par
\qquad While \textsc{Next}$(P)=\lambda$,\par
\qquad\quad Pop the current pair and collect its maximal block $G$ in $B$\par
\qquad\qquad of equal height at $\lambda$, before making any deletion.\par
\qquad\quad Let $v$ be the member of $G$ with smallest $x_v$.\par
\qquad\quad For each $u\in G\setminus\{v\}$ set $(T_{\ell+1}(u),\mathrm{pred}(u))=(\lambda,v)$.\par
\qquad\quad Replace $G$ by $v$ in $B$ and update the affected adjacencies.\par
\qquad For each $u$ with $a_u=\lambda$, remove its entry from $A$,\par
\qquad\quad insert it in $B$ in order of $(Y_u(\lambda),-x_u)$ and update adjacencies.\par
\quad Return the answers and predecessors.
\end{quote}
\end{minipage}\par\smallskip

An update cancels broken adjacencies and schedules each new
neighbor pair only if its meeting parameter is \emph{strictly}
greater than $\lambda$. Immediately before a meeting, all active
lines through it form a contiguous block. A line separating two of
them up to the meeting would also pass through it. Thus an adjacent
pair certifies the next meeting, and a scan in both directions
finds the entire block. Distinct blocks at $\lambda$ are disjoint.
Keeping one survivor in each cannot hide another such block or
expose a new equal-height pair across its boundary. After these
meetings the key $(Y_u(\lambda),-x_u)$ gives the order just to the
right of $\lambda$, including ties among the newly activated lines.
This restores the tree order and the heap certificates for the next
iteration.

For example, start at $(0,0)$ with unrestricted first slope and
use $(1,1),(2,3),(3,5),(4,8),(5,10)$ in the current frame.
At $\ell=1$ and $\lambda=2$ the first three lines meet at height
$-1$. The first gives both others their answers. Only then do the
last two lines enter at height zero, with $(5,10)$ below $(4,8)$
just after the event. The edge between them has slope exactly two
and is ineligible. The answer at $(5,10)$ is $9/4$ from $(1,1)$.

A meeting of $r$ lines removes $r-1$ and costs $O(r\log n)$.
Each line enters at most once. Only $O(n)$ adjacencies are scheduled
over the sweep, and each expired entry is popped at most once.
Sorting and all updates take $O(n\log n)$ time and $O(n)$ space.
\end{proof}

\section{Selecting supporting lines for many chains}\label{sec:time}

A single supporting line through a vertex may hit many chains.
We need a bound that also works on a short interval of the input
order. Write $w$ for the number of points under consideration and
allow the list to contain repeated chains. All marks still refer
to gaps in the slope list of the entire input $P$.

\begin{lemma}\label{lem:hitting}
Let $\CC$ be a list of $m\ge1$ increasing chains of $h\ge3$ edges
on $w$ points of $P$, with $m$ polynomial in $n$. Given the sorted
list of pair slopes of $P$, we can hit every chain at an internal
vertex in deterministic $O(mh\log n)$ time using
\[
 O\bigl(\Phi(w,h)\log(2m)\bigr)\ \text{finite marks},\qquad
 \Phi(w,h)=(w/h)^{3/2}+w^2/h^3.
\]
In particular, for $w=n$ and $h^3\ge n$ we need only
$O((n/h)^{3/2}\log n)$ marks.
\end{lemma}

To choose the marks,
we repeatedly scan the intervals of admissible slopes. A pass
with threshold $r$ selects a mark whenever it hits at least $r$
remaining chains, then deletes those chains. Halving $r$ down to
one ensures coverage. Section~\ref{sec:arbitrary} gives the details.

\subsection{How many chains can one mark hit?}\label{sec:packing}

\begin{lemma}\label{lem:packing}
For a nonempty list of $m$ increasing chains of $h\ge3$ edges on $w$
points, let $D$ be the maximum number hit by a finite mark, counting
multiplicities. Then
\[
               M:=m/D=O\bigl((w/h)^{3/2}+w^2/h^3\bigr).
\]
\end{lemma}

\begin{proof}
For consecutive vertices $u,p,v$, the supporting slopes at $p$ form $(\sg(u,p),\sg(p,v))$. At each point the open
intervals have depth at most $D$, since every nonempty intersection
contains the midpoint of a gap in the global slope list. The closed
intervals have depth at most $2D$ by considering slopes immediately
to either side of each endpoint.

Perturb the $w$ points into general position, preserving horizontal
order and all strict comparisons of pair slopes. There are only
finitely many such inequalities. All chains survive, and at each
point the new open intervals have depth at most $2D$. Indeed,
intervals now meeting had a common point in their original closures.
Otherwise two of the original closed intervals were strictly separated.

\paragraph{Sampling edges.}
For each segment $e$, let $c_e$ be the number of chains using $e$
with both endpoints internal. Before perturbation, the gap immediately
below its slope at its left endpoint hits all these chains if $c_e>0$.
Thus $c_e\le D$. Draw each segment on the perturbed points independently
with probability $c_e/D$. This is a simple graph. Each chain contributes
all but its first and last edges to the sum of the $c_e$, so the
expected number of edges is
\[
                           E=(h-2)M .
\]

Let $C$ be the expected number of unordered pairs of edges crossing
in their relative interiors. We claim that
\begin{equation}\label{eq:cross}
                           C\le (2w+2M)M .
\end{equation}
To see the role of the depth bound, order two crossing segments
$e,f$ by decreasing slope and expand their probability $c_e c_f/D^2$.
Each choice of a chain $A$ contributing to $c_e$ and a chain $B$
contributing to $c_f$ has weight $1/D^2$. Appendix~\ref{app:crossings}
charges the crossing to a lower contact $p$ on $A$. For fixed $B$
and $p$, the common support is determined and each $A$ gives at most
one charge there. If $p$ is internal to $A$, the support slope lies in
its open interval at $p$, allowing at most $2D$ choices of $A$.
Endpoint contacts contribute at most two per $A$ for fixed $B$.
Thus $C\le m(2wD+2m)/D^2$, proving~\eqref{eq:cross}.

\paragraph{Sampling vertices.}
Next sample the vertices independently with probability $\rho$,
independently of the edge sample. Each crossing pair has four distinct endpoints.
Removing at most one edge per surviving crossing pair leaves a simple
planar graph, even if several pairs cross at the same point. Taking
expectations in Euler's bound gives
\begin{equation}\label{eq:planar}
                    \rho^2 E\le 3\rho w+\rho^4 C .
\end{equation}
If $E<6w$, then $hM\le3E<18w$. As $h<w$, this gives
$M<18w/h\le18(w/h)^{3/2}$.
Otherwise set $\rho=6w/E$ to get $E^3\le72w^2 C$. Since $E\ge hM/3$,
\[
                    h^3 M^2=O(w^2(w+M)).
\]
If $M\le w$, substitute $w+M\le2w$ and take square roots to get
$M=O((w/h)^{3/2})$. If $M>w$, substitute $w+M<2M$ and cancel $M$
to obtain $M=O(w^2/h^3)$. The perturbation and sampling are used
only in the proof.
\end{proof}

\subsection{Choosing the marks}\label{sec:arbitrary}

\begin{proof}[Proof of Lemma~\ref{lem:hitting}]
Number each gap by the rank of its lower slope. An internal vertex
with incident slope ranks $i<j$ gives the half-open interval $[i,j)$
of gap indices at that vertex. Give each list entry its own
identifier. Sort all opening and closing events once by vertex and
index, visiting only vertices in the list.

Run passes with $r$ descending through powers of two from the largest
at most $m$ down to one. In a pass sweep each vertex's intervals,
skipping deleted chains. Whenever the depth reaches at least $r$,
select the mark at that gap and delete all chains covering it from
the entire list. Deletions only decrease depths. Thus at the end of
the pass every depth is less than $r$. Since each chain admits a
finite mark, the last pass deletes all chains.

At the start of a pass the maximum depth is less than $2r$, including
in the first pass. Applying Lemma~\ref{lem:packing} to the remaining
list if nonempty shows that it has $O(r\Phi(w,h))$ entries. Each
selection deletes at least $r$, so the pass takes $O(\Phi(w,h))$ marks.
The number of passes is $O(\log(2m))$.

At the current vertex maintain the active intervals in a doubly
linked list with a size counter and pointers from the closing events.
At equal indices process closings before openings, then check the
depth if a gap follows. Checking only at event indices suffices,
since the depth is constant between consecutive events. A selection
flags every active chain as deleted and empties the list. Each
chain occurs at most once at the current vertex. All later events
of flagged chains are skipped. Use fixed orders of vertices and
identifiers to resolve ties. Each pass takes $O(mh)$ time. Finding
the incident slope ranks by binary search, sorting and all passes
together take $O(mh\log n)$ time, since $m$ is polynomial in $n$ and
$h<w\le n$.
\end{proof}

\section{A near-quadratic algorithm for the largest convex subset}\label{sec:packed}

We prove Theorem~\ref{thm:packed}. A mark fixes a vertex at which
we can start tracing a polygon. We would like to try every start in
one sweep. The difficulty is to tell whether a walk ends at the
\emph{same} start. We encode this test in an integer whose length
depends on the number of marks and the length of the longest chain.
When the chains are long, Section~\ref{sec:time} lets us reduce the
number of marks before the sweep.

\subsection{One turn in angular order}\label{sec:one-turn}

Work after the shear and the preliminary cases of Section~\ref{sec:paths}.
Put $b=\lceil\log_2(2n)\rceil$. Let $U$ be the largest number of
\emph{vertices} of an increasing or decreasing chain and $K$ the
optimum polygon size. Closing a chain by its chord and splitting
a polygon at its horizontal extremes give
\[
                         K/2\le U\le K .
\]
Compute $U$ by sorting rightward edges by slope. Start with score
one at every point and, for each edge $uv$ in increasing slope order,
maximize the score at $v$ with the score at $u$ plus one. Read all
scores for a group of equal slopes before applying any updates.
After each group the scores are the longest chain sizes ending at
the respective points using only slopes processed so far, by induction
on the last edge. Reset and repeat in decreasing order. Updating
only touched points gives $O(n^2 b)$ time including sorting.

Sort all directed edges counterclockwise from the downward vertical.
A finite mark $(p,\theta)$ specifies a cut at the rightward direction
of slope $\theta$. An initial mark specifies the downward vertical.
No edge ties a cut. Start at $p$ just after the cut and take edges in
strictly increasing angular order for one revolution, skipping edges
at will.

\begin{lemma}\label{lem:turn}
The walks of at least three edges that return to $p$ in this sweep
are exactly the counterclockwise boundaries of convex polygons
with $p$ leftmost in the frame of Lemma~\ref{lem:support}.
\end{lemma}
\begin{proof}
For a finite mark the determinant-one map~\eqref{eq:frame} sends
$(1,\theta)$ to $(0,-1)$ and preserves cyclic order of directions.
For an initial mark use the identity. No edge in the new frame is
vertical. A returning walk first moves right and then left, with
both parts nonempty. The rightward part has strictly increasing
slopes and the reversed leftward part strictly decreasing slopes.
They have the same endpoints, so Lemma~\ref{lem:join} gives a convex
polygon. Conversely its two boundaries in this order form just
such a walk.
\end{proof}

\subsection{Testing many marks at once}\label{sec:batch}

\begin{lemma}\label{lem:batch}
Given $1\le r\le n^3$ distinct marks, we can find a largest polygon
accepted by any of their sweeps, or report that none exists, in
$O(n^2 b+rU^2 b)$ time on the exact real RAM. The packed integers
have $O(rU^2 b)$ bits.
\end{lemma}

\begin{proof}
Number the marks $0,\ldots,r-1$, with marked points $p_i$. Sweep two
copies of the angular order. Start walks at the first copy of each
cut and read answers at the second. For each $i,j,\ell$, let
$N_{ij\ell}$ count the $\ell$-edge walks from $p_i$ at cut $i$ in
the first copy to $p_j$ at cut $j$ in the second. Only $i=j$ gives
the prescribed return test. We need the largest $\ell\ge3$ with
$\sum_i N_{ii\ell}>0$.

\paragraph{Encoding.}
Set $R=4U$, $B=2^{16(U+1)b}$ and $X=B^{R+1}$.
A base-$X$ digit holds $R+1$ base-$B$ digits, one per length.
Initialize $F(v)=0$ for every point and $S=0$. During the sweep use
the following updates.
\[
\begin{array}{ll}
 \text{First copy of cut }i & F(p_i)\gets F(p_i)+X^i,\\
 \text{Directed edge }uv\text{ in either copy} & F(v)\gets F(v)+B F(u),\\
 \text{Second copy of cut }j & S\gets S+X^{r-1-j}F(p_j).
\end{array}
\]
For equal directions use the old values for the entire group.
In particular, if several such edges enter $v$, add all their
contributions to the old value at $v$.
Marks sharing a cut contribute only additions in the first copy and
only reads of $F$ in the second. Each traversed edge contributes a
factor $B$, so induction over the events gives
\begin{equation}\label{eq:encoded}
             S=\sum_{i,j,\ell} N_{ij\ell}\,X^{r-1+i-j}B^\ell .
\end{equation}

Split the two copies at the vertical directions. Within each of the
four half-turns a walk gives an increasing chain or, upon reversal,
a decreasing one. Even a partial walk has at most $4(U-1)<R$ edges.
For fixed exponents of $X$ and $B$, the choice of $i$ determines $j$.
Specifying $i$ and the next vertex and copy for each step gives at
most $r(2n)^R<B$ walks. The same bound holds for partial walks at
a vertex. Hence there are no carries, $F(v)<X^r$ and $S<X^{2r-1}$.
The middle block, of index $r-1$, is exactly
\[
                  \sum_{\ell=0}^{R}\Bigl(\sum_i N_{ii\ell}\Bigr) B^\ell .
\]
For example, with two marks the three blocks, from low to high,
count walks from mark $0$ to mark $1$, returns to either mark,
and walks from mark $1$ to mark $0$, respectively. Even if
$p_0=p_1$, reaching the right point at the wrong cut contributes
only to an outer block.

\paragraph{Decoding with field operations.}
Take the remainder of $S$ modulo $X^r$ and the integer quotient of
that remainder by $X^{r-1}$. To compute a quotient and remainder,
double the divisor until it exceeds the dividend. Reverse the
doublings by exact halving. At each step subtract the current
multiple if it fits, double the quotient accumulated so far and
add one if a subtraction was made. This takes $O(r\log X)$ operations
for the two divisions. No doubled divisor exceeds $\max\{X^r,2S\}$.
Read the length digits of the resulting block from high to low,
each time keeping the remainder. Each quotient is below $B$, so
these divisions take $O(R\log B)$ operations altogether. Forming
$B$ by doubling and the powers of $B$ and $X$ by successive
multiplications fits the same bound. All packed values have
$O(r\log X)=O(rU^2b)$ bits. We use neither floor nor access to
individual bits of a real register. All loop counters, including
the number of doublings, are polynomial in $n$ and use $O(\log n)$
bits.

\paragraph{Recovering a polygon.}
If there is no nonzero digit of index at least three in the middle
block, report infeasibility. Otherwise let $\ell$ be the largest
such index. Maintain a list containing at least one mark that attains
$\ell$. When its size is $m>1$, renumber and test the first
$q=\lfloor m/2\rfloor$ marks. Keep these if they attain $\ell$ and
the remaining marks otherwise. The two halves partition the possible
returns, so the invariant holds until just one mark remains.

From its point $p$ sweep one revolution with score zero at $p$ and
$-\infty$ elsewhere. Maximize the number of edges, recording each
improvement with a pointer to the predecessor record read before
the current direction group. The final score at $p$ is $\ell$.
Following these immutable records and reversing the walk recovers
the polygon by Lemma~\ref{lem:turn}.

\paragraph{Cost.}
Sort the directed edges once in $O(n^2b)$ time. The initial test
and each of at most $\lceil\log_2 r\rceil$ bisection tests scan
the entire edge list twice. Including the final one-turn sweep,
the scans cost $O(n^2(1+\log r))=O(n^2b)$ since $r\le n^3$.
For a test of $q$ marks, sorting its cuts costs $O(qb)$ and encoding
and decoding the blocks costs $O(qU^2b)$ in addition to the scans.
If $m'$ marks remain after a bisection, then
$m'\le\lceil m/2\rceil$, so $q\le m-m'$. Summing gives at most
$r-1$ tested marks beyond the initial $r$. Thus the total cost is
$O(n^2b+rU^2b)$.
\end{proof}

\subsection{Reducing the number of marks}\label{sec:windows}

Testing all $n$ initial marks suffices for correctness, since every
polygon has a leftmost vertex. Lemma~\ref{lem:batch} gives the
desired time for this test when $U^2\le 1024nb$. For larger $U$, our target is
$O((n/U)^2 b)$ marks. We show that some optimum admits a sequence
of replacements in short intervals of the horizontal order.

\paragraph{The algorithm.}
Suppose $U^2>1024nb$. Let $d=\lceil n/U\rceil$ and let $t_*$ be
the largest power of two satisfying $64dt_*^2\le U^2$. In particular
$t_*\ge4$. Use the scales $t=4,8,\ldots,t_*$ and block lengths
$s_t=64dt$. Run once on the sheared points and once after reflecting
$y\mapsto-y$, and take the better answer. In each run all marks use
the gaps between slopes of pairs from the \emph{entire} point set,
even when a chain computation is restricted to a window.

For every pair $u<p$ at most $s_4$ ranks apart, take the mark at
$p$ in the gap immediately above $\sg(u,p)$, if that gap exists.
At each scale $t$ do the following.
\begin{enumerate}\setlength{\itemsep}{1pt}
\item Partition the horizontal order into consecutive blocks of $s_t$
points, with a possibly shorter final block. Each block together with
its successor, if any, forms a window. Assign each current mark to
the window beginning with the block of its point.
\item Within its window extend each mark by $t$ edges using
Section~\ref{sec:operations}. Keep one minimizing chain per reachable
endpoint. Pool the chosen chains of all marks assigned to the window.
\item Apply Lemma~\ref{lem:hitting} to each nonempty pool. Take the
union of the resulting marks, discarding duplicates. These are the
marks for the next scale.
\end{enumerate}
After scale $t_*$ test the resulting batch by Lemma~\ref{lem:batch}
if it is nonempty. No intermediate batch needs to be tested.

\begin{lemma}\label{lem:dense}
Fix an optimum. In one run its longer chain $C_0,\ldots,C_a$ is
increasing. For some $1\le i\le\lfloor U/8\rfloor$ and every scale $t$,
the ranks of $C_{i-1}$ and $C_{i+2t}$ differ by at most $s_t$.
\end{lemma}

\begin{proof}
Write $\rho_j$ for the horizontal rank of $C_j$. Choose $r$ maximizing
$\rho_r-16dr$ over $0\le r\le a$. Comparison with index zero gives
$16dr\le \rho_r-\rho_0<n\le dU$. Thus $i=r+1\le\lfloor U/8\rfloor$
since $U>32$. As $a\ge K/2\ge U/2$ and $t_*\le U/8$, the index
$i+2t$ exists at every scale. Maximality at $r$ gives
\[
       \rho_{i+2t}-\rho_{i-1}\le16d(2t+1)\le64dt=s_t .
\]
The same $i$ works at all scales. The algorithm need not know it.
\end{proof}

\begin{proof}[Proof of Theorem~\ref{thm:packed}]
The small case follows by testing all initial marks. In the other
case fix the chain and $i$ of Lemma~\ref{lem:dense}. At the start
of scale $t$ we maintain an optimum in which only positions
$i,\ldots,i+t-1$ of this chain may have changed, and a current mark
hits one of these positions. Initially the gap just above
$\sg(C_{i-1},C_i)$ exists because the outgoing slope is larger.
The rank bound at scale four ensures that this mark was selected.

Let $j$ be the hit position and use the original $C$ for rank
comparisons at unchanged positions. Since $i+t\le j+t\le i+2t-1$, the
vertex at $j+t$ and the vertex at $i-1$ are unchanged. The whole
piece from $j$ to $j+t$ lies between $C_{i-1}$ and $C_{i+2t}$.
Their ranks differ by at most $s_t$, so the piece fits in the window
assigned to the mark. By Lemmas~\ref{lem:replace} and~\ref{lem:join}
the chosen chain to the same endpoint gives another optimum.
A new mark hits it strictly between $j$ and $j+t$, giving the
invariant for $2t$. In particular a final mark supports an optimum.
Lemmas~\ref{lem:support} and~\ref{lem:turn} show that the final
test finds one.

\paragraph{Cost of choosing the marks.}
We have $t_*=\Theta(U/\sqrt d)$ and $dU\le2n$. Since
$dt\le U\sqrt d/8\le n/4$, there are $O(n/(dt))$ windows.
Each contains $w=O(dt)$ points. Lemma~\ref{lem:hitting} gives
$O((d^{3/2}+d^2/t)b)$ marks per nonempty pool, hence
\[
                  O\bigl((n\sqrt d/t+nd/t^2)b\bigr)
\]
marks after scale $t$. This bound holds also before the scale,
by doubling for $t>4$ and by the initial $O(ns_4)=O(nd)$ count
for $t=4$. All lists have polynomial size. Lemma~\ref{lem:layer}
takes $O(wtb)$ time per mark including reconstruction of at most
$w$ chains. Lemma~\ref{lem:hitting} takes the same time per
contributing mark, summed within a window. This budget also covers
sorting and removing duplicate marks. Summing the costs over scales
gives
\[
 O\left(\sum_{t=4,8,\ldots,t_*}(nd^{3/2}t+nd^2)b^2\right)
 =O(nd^{3/2}t_*b^2+nd^2 b^3)=O(n^2 b^2),
\]
since $d\le 2n/U$, $U^2>1024nb$ and hence $d^2=O(n/b)$.
Computing the global slope list and $U$ takes $O(n^2b)$ time.
All scale parameters can be found by doubling and integer comparisons,
with binary search for $d$.

\paragraph{Cost of the final test.}
At $t=t_*$ we have $n\sqrt d/t_*=O(nd/U)=O(d^2)$ and
$nd/t_*^2=O(nd^2/U^2)=O(d^2)$. Thus the final batch has
$r=O(d^2 b)$ marks, giving $rU^2 b=O(n^2 b^2)$. In the small case
$r=n$ and $U^2=O(nb)$ give the same estimate. Lemma~\ref{lem:batch}
now bounds both the total time and the bit length of every packed
integer by $O(n^2\log^2 n)$.
\end{proof}

\section{Applications}\label{sec:apps}

Counting and vertex weights follow from unambiguity alone. For
quadrilaterals, area and visibility we use the geometric structure
of the construction. The last three reductions use only an algorithm
for the ordinary problem.

\subsection{Counting and weighting empty convex polygons}\label{sec:count}

\begin{corollary}\label{cor:count}
Given $n$ points in general position, we can count all empty
convex polygons in $O(n^2\log n)$ arithmetic operations. For
$3\le k\le n$, we can count them separately for all sizes from
three through $k$ in $O(kn^2\log n)$ arithmetic operations.
For $n\ge3$ a maximum-weight empty convex polygon for arbitrary real
vertex weights can be found in $O(n^2\log n)$ time.
\end{corollary}
\begin{proof}
Use the DAG of Section~\ref{sec:terrain-arithmetic} for each anchor.
Set the source count to one. In topological order sum the counts of
the immediate predecessors at each other node. By unambiguity the
sink count is the number of polygons for this anchor. Sum over anchors.
For the distribution keep counts by length through $k$, shifting by one
at a labeled node. For weights, instead maximize path weight, assigning
each letter its vertex weight, each $\eps$-node zero and unreachable
states $-\infty$. The graph already enforces the minimum size.
For $n<3$ the count is zero and we report infeasibility.
\end{proof}

A set in convex position gives a total count of $\Theta(n)$ bits.
We charge one operation per addition or multiplication. With
polynomially bounded integer coordinates, the counting bounds hold
on the word RAM for counts modulo a positive word-size integer.
For fixed $k$, prune the size-expanded graph to paths reaching an
accepting sink. Each remaining partial count is at most
$\sum_{j=3}^k\binom nj$, since appending a fixed accepting suffix
gives distinct polygons. Thus $O(\log n)$ bits suffice.

Taking $k=3$ saves a logarithmic factor over the bound announced
in~\cite{Dobbins26}. For comparison, Mitchell et al.~\cite{MRSW95}
count ordinary and empty convex polygons in cubic time. Bae~\cite{Bae22}
counts empty convex polygons in $O(T)$ operations, or $O(kT)$ for
the distribution. Interleaving Bae's algorithm and ours until one
finishes replaces $n^2\log n$ by $\min\{T,n^2\log n\}$ in both bounds.

\paragraph{Counts at all vertices.}
A forward and a backward pass count paths to and from each node.
Their product counts paths through that node by concatenation.
Add it to the answer for its label, including the anchor and skipping
$\eps$-nodes. Each polygon contributes once at each of its vertices,
so all incidence counts take $O(n^2\log n)$ arithmetic operations.

\subsection{Counting empty quadrilaterals}
\label{sec:quad}

For $a,b$ in increasing lexicographic order of $(x,y)$, let
$t^+_{ab}$ and $t^-_{ab}$ count points $c$ for which $abc$ is
empty and $\ori(a,b,c)$ is positive or negative, respectively.
Sung and Bae~\cite{SB21} count the two kinds of empty quadrilaterals
in $O(T)$ time. We obtain all the edge counts by restricting the
visibility queries of Section~\ref{sec:cliques}.

\begin{theorem}\label{thm:quad}
For $n$ points in general position we can compute all $t^+_{ab},t^-_{ab}$
in deterministic $O(n^2\log n)$ time. In the same time we can
count the convex and nonconvex empty simple quadrilaterals
separately. We count boundary cycles up to rotation and reversal.
\end{theorem}

We will need to count visible neighbors only up to a prescribed
position on each side of a vertex. Taking the full range on both
sides and adding one for the vertex itself gives the terrain visibility
index. For equally
spaced vertices see~\cite[Theorem~3.1]{ABCKLST18} for an
$O(h\log^2 h)$ algorithm.

\begin{lemma}[Visible predecessors in prescribed suffixes]\label{lem:suffixcounts}
On a terrain of $h$ vertices in general position, prescribe at
each vertex $y$ any suffix of the positions strictly to its left,
possibly empty. We can count its visible predecessors in that suffix
for every $y$ in deterministic $O(h\log(2h))$ total time. The same
holds for prescribed prefixes on the right.
\end{lemma}

\begin{proof}
Use the cut arrays of Section~\ref{sec:terrain}. Keep the sweeps of
Section~\ref{sec:cliques} at their original times, assign each
fresh output value one and evaluate the network of
Lemma~\ref{lem:cliquesweep}
by path sums. Each current key contributes once. At $y$ ignore answers to
queries disjoint from the suffix and intersect a straddling query
with it in its original slot. By~\eqref{eq:cutadj} the retained
sums count exactly the desired neighbors.

The left siblings on the path to $y$ are disjoint, as are its query
intervals in each sibling. Thus at most one endpoint per $y$ changes
over all cuts, adding at most one occupied square per scale. The
original total occupancy is $O(h\log(2h))$ by
Lemmas~\ref{lem:cliquesquares} and~\ref{lem:amort}, and the modified
total grows by at most this much. Lemma~\ref{lem:cliquesweep}
requires no order condition. Aggregates count distinct keys and fit
in one word. Reversing horizontal order gives the prefix case.
\end{proof}

\begin{proof}[Proof of Theorem~\ref{thm:quad}]
For $n<3$ all counts vanish. Otherwise shear as in Section~\ref{sec:reduction}
so horizontal order agrees with lexicographic order. Fix $a$ and
form its right terrain. By Lemma~\ref{lem:projection} the visible
neighbors $c$ of $b$ give exactly the empty triangles with $x_c>x_a$.
Neighbors after $b$ contribute to $t^+_{ab}$, those before it to
$t^-_{ab}$. Use full ranges on both sides.

For $x_c<x_a$ fix $b$, reflect $x\mapsto-x$, and form its right
terrain. A point $u$ originally left of $b$ has height $1/(x_b-x_u)$,
so the desired $c$ are precisely the visible neighbors lower than $a$.
Neighbors after $a$ contribute to $t^+_{ab}$ and those before it
to $t^-_{ab}$, since reflection and exchanging $a,b$ each reverse
orientation. On either side stop just before the
first higher vertex, or use the whole side if none exists. All
intervening vertices are lower, and that higher vertex blocks every
chord to a lower vertex farther away. Heights are distinct.
Two linear stack scans find all boundaries by popping lower vertices
before reading the nearest higher one. Lemma~\ref{lem:suffixcounts}
on all terrains gives $O(n^2\log n)$ time for the two disjoint cases.

Write $C,N$ for the convex and nonconvex counts. As in~\cite[Lemma~5]{SB22}, summing over unordered pairs gives
\[
 \sum_{x_a<x_b}t^+_{ab}t^-_{ab}=2C+N.
\]
Indeed two empty triangles on opposite sides of the common edge
form a simple empty cycle with that interior diagonal distinguished.
Cutting recovers the pair. A convex cycle has two interior diagonals
and a nonconvex one has one. Compute $C$ by
Corollary~\ref{cor:count} at $k=4$, then subtract $2C$. An outer
triangle and one interior point give three nonconvex cycles. Both
counts vanish for $n<4$. The sum is $O(n^4)$ and the fixed-size
computation uses $O(\log n)$-bit counts by Section~\ref{sec:count}.
\end{proof}

Interleaving with~\cite{SB21} gives both counts in $O(\min\{T,n^2\log n\})$ time.

\subsection{Maximum area of an empty convex polygon}\label{sec:area}

The area added by a vertex depends on its predecessor. We group
the possible predecessors and optimize over each group at once.

\begin{theorem}\label{thm:area}
Given $n$ points in general position, we can find a maximum-area
empty convex polygon with vertices among the input points in
deterministic $O(n^2\log^4 n)$ time. If exactly $k$ vertices are
required, $3\le k\le n$, the time is $O(kn^2\log^4 n)$. In either
case we report infeasibility if appropriate.
\end{theorem}

The cubic bound follows by taking one color
in~\cite[p.~6 of the authors' version]{BS11}. See
also~\cite[p.~88 and Lemma~2]{DHT14}. For prescribed size
Table~\ref{tab:consequences} uses~\cite[Theorem~5.2]{EORW92}.
Keikha~\cite[Theorem~1]{Keikha21} states an $O(n^3\log k)$ bound for
monotone decomposable objectives, $k<n$. One can penalize each
interior point by more than the input hull area, since in general
position the penalty adds across a diagonal. Our bound improves on
that estimate when $k\log^4 n=o(n\log k)$.

\begin{proof}
For $n<3$ report infeasibility. Fix the leftmost vertex $p$, form its terrain,
and let $v_x$ be the vector from $p$ to the point of terrain index
$x$ in the sheared plane. The shear preserves area. For a feasible
word $x_1,\ldots,x_h$ after $p$, the positively oriented fan triangles
have disjoint interiors, so twice the area is
$\sum_{i<h}\det(v_{x_i},v_{x_{i+1}})$.

\paragraph{Recurrence.}
Use the groups of Lemma~\ref{lem:cuts}. Write $W\to I$ for a connection
from an output at $x(W)$ to an input at $y(I)$, and $I'\sim W$ for
local compatibility. Let $D_j$ maximize the sum for $j$ letters
after $p$. At an input the entering edge has been charged, and at an
output the leaving edge has yet to be chosen. Set $D_1(W)=0$,
$D_1(I)=-\infty$. For $1\le j<k-1$ use
\[
\begin{aligned}
 D_{j+1}(I)&=\max_{W\to I}\{D_j(W)+\det(v_{x(W)},v_{y(I)})\},\\
 D_{j+1}(W)&=\max_{I'\sim W}D_{j+1}(I').
\end{aligned}
\]
An empty maximum is $-\infty$. For unrestricted size omit subscripts
and allow a start of value zero at each output. Maximize over inputs
and anchors, requiring $j=k-1$ for prescribed size. Ending at an input
ensures at least three vertices. Report infeasibility if every answer
is $-\infty$.

By Lemma~\ref{lem:sweepgroups} the rows in each input and
the columns in each output agree in the full matrix. Thus every prefix reaching an
input permits the same next vertices. After the next edge, the
distance-one and distance-two tests of Section~\ref{sec:cliques}
forget the predecessor. Every compatible prefix can use every
successor of an output, with the same increment for a given edge.
This proves the recurrence by induction. The compatible inputs form
nested prefixes, so one scan evaluates all local maxima per layer.

At each bisection solve the left half, process the cut, then solve
the right half. Evaluate outputs at leaves. Every predecessor lies
in a left sibling along the path to the target leaf, so all its
contributions have arrived before evaluation. Each input belongs
to one cut, whose left scores are final at processing time.

\paragraph{Grouping the transitions.}
Fix a cut of side $s$ and one layer. Retain the original times of
all writes and queries, including those for discarded groups.
A write $W$ at key $x$ stays current on a time interval $J_W$ ending
just before the next write at $x$ or at the end. Query $I$ at
time $t_I$ asks for the range $K_I$. Thus $W\to I$ exactly when
$t_I\in J_W$ and $x\in K_I$. In separate dyadic trees for times
and keys, write $C(J)$ for the maximal tree intervals in $J$ and
$A(u)$ for all tree intervals containing $u$. Place each reachable
write in lists indexed by $C(J_W)\times A(x)$ and each surviving
query in lists indexed by $A(t_I)\times C(K_I)$. Since $C(J)$
partitions $J$, a connected pair occurs together exactly once and
a disconnected pair never does. Sorting the $O(s\log^2(2s))$ entries
by index builds the lists.

\paragraph{Support queries.}
For a list of $a$ writes and $b$ queries, both positive, let $z_i$
be $v_{x(W_i)}$ rotated counterclockwise by $\pi/2$, $d_i$ the
current score at $W_i$, and $L_i=(z_i,d_i)$. Querying $q=v_{y(I)}$
requires a maximizer of
$\langle L_i,(q,1)\rangle=d_i+\langle z_i,q\rangle$.
All lifetimes contain the same time block, whereas writes to one key
have disjoint lifetimes. Hence the keys are distinct.
No three $z_i$ are collinear, though the lifts can be coplanar,
as when all $d_i=0$.

The formalization~\cite{ConvexLean} uses the upper hull of the
lifts and a persistent sweep for point location. The positive-area
cells of maximizers cover a rectangle enclosing the queries.
Searching the sweep snapshots by abscissa and then the ordered
bands in a snapshot returns a maximizing write, including on cell
boundaries. The total cost is $O((a+b)\log(2(a+1)))$. We give below
an alternative implementation of the same support queries using
standard hull and point-location algorithms.

For $a\le3$ scan the list. Otherwise solve
$d_i=c+\langle w,z_i\rangle$ for the first three lifts and check
the rest in linear time. If all agree, maximize
$\langle z_i,q+w\rangle$ on the planar convex hull. Any write works
for $q+w=0$. Otherwise binary search the cyclic outward edge normals
using half-plane and determinant tests. Take the common vertex of
the bracketing edges or either endpoint on a tie.

\paragraph{Size of the subdivision.}
In the remaining case build the three-dimensional hull $H$ of the
lifts, merging coplanar facets, in deterministic $O(a\log a)$
time~\cite[pp.~91--92]{PH77}. A linear objective attains its maximum
at a vertex, so we can discard all other lifts. Let $f_i(q)=
d_i+\langle z_i,q\rangle$ and choose in $O(b)$ time a rectangle $R$
strictly enclosing the queries. The closed region where vertex $L_i$
is optimal within $R$ is
\[
 C_i=R\cap\bigcap_{L_iL_j\in E(H)}\{q:f_i(q)\ge f_j(q)\}.
\]
Indeed, the directions of the incident edges generate the cone of
feasible directions at $L_i$. If moving along any of them cannot
increase the objective, neither can moving to any point of $H$.

At a vertex of degree $\delta_i$ this is an intersection of
$\delta_i+4$ half-planes. Each bounding line contributes at most
one side by convexity. Thus the total number of sides, counted
with multiplicity, is at most
$2|E(H)|+4|V(H)|=O(a)$ by Euler's formula, even for nonsimplicial
facets. Half-plane intersection takes $O(\delta_i\log\delta_i)$
time per vertex~\cite[Section~4.2]{dBCKO08}, hence $O(a\log a)$ in all.

\paragraph{Matching cells and answering queries.}
Keep the closed cells of positive area. They cover $R$ because
interior points with a unique maximizer are dense in $R$ and the
union of finitely many closed cells is closed. For distinct vertices
$L_i,L_j$ the equality $f_i=f_j$ defines a line $\lambda_{ij}$,
since $z_i\ne z_j$. At a point of $C_i$ on this line, $L_j$ also
maximizes the objective. By symmetry,
\[
 C_i\cap C_j=C_i\cap\lambda_{ij}=C_j\cap\lambda_{ij}.
\]
The cells lie in opposite closed half-planes. If they meet,
the line supports both and cuts out the same entire face of each.
After deleting redundant collinear vertices, this face is a common
vertex or a full edge of both cells.

Match edges by sorting their unordered endpoint pairs and triangulate
each cell, labeling its triangles by its maximizing write. The resulting
subdivision admits linear preprocessing for $O(\log a)$-time planar
point location~\cite{Kirk83}. To handle ties, locate
$q+(\varepsilon,\varepsilon^2)$ for symbolic positive infinitesimal
$\varepsilon$. Each orientation test against an edge uses the first
nonzero coefficient in increasing degree, in constant time. The
perturbed point stays inside $R$, and the returned closed cell
contains $q$ by continuity.

Each list costs $O((a+b)\log(2s))$ time, including the planar case.
Take the best answer over each input's lists. Store maximizing writes
and local choices, including starts, to trace back a best polygon.
Sorting and searches take $O(s\log^3(2s))$ per cut per layer.
The sum of $s$ is $O(n)$ at each of $O(\log n)$ levels. Even
Section~\ref{sec:baseline} with individual rays
(Section~\ref{sec:one-ray}) builds the groups in $O(n\log^2 n)$
per anchor, independently of Appendix~\ref{app:sweep}. Summing
$O(n\log^4 n)$ over anchors and, when prescribed, $k-1$ layers
proves the theorem.
\end{proof}

\subsection{Cliques in the visibility graph of a simple polygon}\label{sec:vis}

Let $P$ be a closed simple polygon given by its $n$ vertices in
boundary order. Its visibility graph $G(P)$ joins pairs whose segment
lies in $P$. Put $m=|E(G(P))|$, including sides. With coordinates,
the earlier bounds are $O(nm)$ for maximum clique~\cite[p.~2]{CS15}
and cubic for nonnegative weights~\cite[Section~3]{ES00}. The main
algorithm of~\cite{CS15} assumes only the graph and boundary cycle.
Following the use of neighborhoods and fans in~\cite[Section~2]{GSBG07}
and the relation between fans and terrains~\cite{Silva20}, we avoid
listing edges induced by each neighborhood.

\begin{theorem}\label{thm:vis}
For such a polygon with vertices in general position we can construct
an unambiguous DAG of size $O(m\log n)$ representing all cliques of
$G(P)$ in deterministic $O(m\log n)$ time. In the same time we
can find a maximum clique or a maximum-weight nonempty clique for
arbitrary real vertex weights. Counting all cliques takes
$O(m\log n)$ arithmetic operations.
\end{theorem}

\begin{proof}
After the containment-preserving shear of Section~\ref{sec:reduction},
fix a clique's leftmost vertex $p$. Split its visible right neighbors
$S_p$ by the at most two components of the intersection of its closed
interior angle with the open right semicircle.
Project each component about $p$ by~\eqref{eq:project}.

\paragraph{Visibility.}
Two vertices $q,r\in S_p$ see each other exactly when they lie in
one component and see each other in its terrain. Indeed, if
$qr\subseteq P$, the triangle boundary lies in $P$, hence so does
the triangle since the complement of $P$ is connected and unbounded.
The open triangle has no boundary vertex of $P$. Its directions at
$p$ lie in one component, and Lemma~\ref{lem:projection} gives
terrain visibility.

Conversely, suppose $q,r$ lie in one component but $qr$ leaves $P$.
The open triangle contains interior points near $p$ and exterior
points near the base, so it meets $\partial P$. We must find a
blocking vertex visible from $p$. First, a visible diagonal is
interior except at its endpoints. General position excludes contact
with a third vertex or overlap with an edge, and a transverse
crossing would leave $P$. A visible side between adjacent vertices
is itself a boundary edge.

Take $\lambda$ affine with $\lambda(p)=0$ and
$\lambda(q)=\lambda(r)=1$. From any nonvertex boundary point in the
open triangle follow its edge in a direction of nonincreasing
$\lambda$. This cannot reach the base, cross a radial side by the
preceding observation, or end at a third vertex on a side.
It cannot reach $p$ either, since the intermediate directions
are locally interior. Thus it ends at a vertex in the open triangle.
Choose such a vertex $w$ of minimum $\lambda$. If $pw$ leaves $P$,
a boundary point of its open segment has smaller $\lambda$ and
either is or leads to a better vertex, a contradiction. Hence $w$
is retained in this component and projects strictly above the
chord of $q,r$, proving the claim.

\paragraph{Assembly.}
Apply Theorem~\ref{thm:clique} in each nonempty component. Use one
bit to require at least one label and prepend $p$. A singleton
component gives one pair. Add each singleton $\{p\}$ once and one path for the
empty clique. Every clique of size at least two occurs in the
unique branch determined by its first two letters, and that branch
is unambiguous.

The formalization~\cite{ConvexLean} reports all $m$ visible pairs,
including sides, in $O(m\log n)$ time. Alternatively, triangulate
in $O(n\log n)$ time~\cite{dBCKO08} and report the visible diagonals
in $O(m)$ time~\cite{Her89}. The open-segment criterion agrees by the
observation above. Add boundary edges in this case.
Since $\sum_p|S_p|=m\ge n$, sorting and construction take
$O(m\log n)$ time. Count paths by additions as in
Section~\ref{sec:count}, charging one operation each even for the
$\Theta(n)$-bit answer on a convex polygon. For optimization exclude
the empty path and assign $-\infty$ to unreachable states, allowing
all-negative weights.
\end{proof}

The split matters at a reflex vertex. For the polygon with boundary
$p=(0,0), r=(3,3), u=(-2,0), q=(2,-2)$, vertex $p$ sees both $q$
and $r$, yet $qr$ leaves the polygon. They would be consecutive
in a single terrain.

\paragraph{Area with vertices restricted to those of $P$.}
For a clique of size at least three, all its triangles, hence its
hull, lie in $P$. No boundary vertex is interior to this hull or,
by general position, internal to an edge. Thus the clique forms an
empty convex polygon in canonical order. Conversely every convex
polygon contained in $P$ on vertices of $P$ gives a clique. For a prescribed
highest vertex see the quadratic algorithm of~\cite[Section~2.3]{CCKSV17}.
Applying Section~\ref{sec:area} with fixed $p$ to each component
gives a maximum-area such polygon in $O(m\log^4 n)$ total time.

\paragraph{Tightness for dense visibility graphs.}\label{app:vislower}
The $O(m\log n)$ size in Theorem~\ref{thm:vis} is tight in canonical
order, even allowing several paths per six-vertex clique.
Use the hexagons of Appendix~\ref{app:anchors} with parameter $h$.
Write $A_1,\ldots,A_{3h}$ for the near points in horizontal order
(consecutive triples $S_i,D_i,T_i$) and $Y_1,\ldots,Y_h$ for the
remote points in angular order from the origin. By taking $\lambda$,
then $\eta$, then the perturbation sufficiently small, the remote
order is the same from every $A_a$. The remote points lie to the
right of the near points. Slopes between near points exceed $1/2$
and those from near to remote points are below $1/5$, by the strict
separations in that construction.

Take the boundary $A_1,Y_1,\ldots,Y_h,A_{3h},A_{3h-1},\ldots,A_2$.
The near chain is horizontally monotone, the remote chain is simple
by angular order, and their horizontal ranges are disjoint. The two
joining edges have all other vertices to their left by the extreme
directions and slope separation. Thus the polygon is simple and
counterclockwise. For any $a$, it is tiled by the triangles
\[
 A_aY_jY_{j+1}\ (j<h),\qquad
 Y_1A_{i+1}A_i\ (i<a),\qquad
 Y_hA_{i+1}A_i\ (a\le i<3h).
\]
Indeed all orientations are positive and the directed boundaries
cancel to the polygon boundary. Away from the edges the sum of
winding numbers therefore counts one covering triangle inside and
none outside. Taking closures proves the tiling. Hence all
near-to-remote pairs are visible and $m=\Theta(h^2)$.

Each witness $S_i,p,b,q,T_i,D_i$ is a clique. In the fan at $S_i$
the three remote vertices see one another by the visibility test
above, since their pairwise triangles with $S_i$ are empty.
In the tiling for $a=3h$, the triangles on $S_iD_i,D_iT_i$ form
the convex quadrilateral $S_i,Y_1,T_i,D_i$. The turn at $Y_1$
follows from slope separation, the turn at $D_i$ from
$\sg(D_i,T_i)<\sg(S_i,D_i)$, and the other two from the triangles.
Thus $S_iT_i$ is visible as well. Every clique of size six gives an
empty hexagon, so the same forbidden splices at $b$ as in
Appendix~\ref{app:anchors} force $\Omega(h^2\log h)=\Omega(m\log n)$
nodes. The lower bound concerns representation size only.

\subsection{Convex covers and two selection problems}\label{app:applications}

Allow collinearities and write $F(n)=n^2\log^2(2n)$ with packed
counts on the exact real RAM or $F(n)=n^{7/3}\log^{5/3}(2n)$ under
the assumptions of Theorem~\ref{thm:main}.

\paragraph{Convex covers.}\label{cor:cover}
Let $\kappa$ be the minimum number of subsets in convex position
covering a nonempty point set, and $K$ the size of a largest such
subset. The greedy algorithm of~\cite[Theorem~11]{Arkin01} gives a
cover of size at most $\kappa H_K$, where $H_K=\sum_{j=1}^K1/j$.
We reduce its running time from $O(\kappa n^3)$ with a cubic subroutine
to $O(\kappa F(n))$.

Indeed, assign each point to one set of an optimal cover, preserving
convex position. At step $i$ remove a largest convex subset of size
$a_i$ from the $r_i$ remaining points, charging $1/a_i$ per removed
point. An optimal set with $s>0$ remaining points that loses $b$ pays
$b/a_i\le b/s\le\sum_{j=s-b+1}^s1/j$. Thus it pays at most $H_K$
in all, and each step costs one. Also $a_i\ge r_i/\kappa$, so
$\sum_i F(r_i)\le (F(n)/n)\sum_i r_i\le\kappa F(n)$.

\paragraph{Selection.}\label{cor:envelopes}\label{cor:voronoi}
In $O(F(n))$ time we can select a largest subfamily of $n$ distinct
affine functions of one variable in which each function is strictly highest or lowest
on some open interval. Among $n$ distinct planar sites we can likewise select
a largest subset in which every site is uniquely farthest from some
point. Equivalently, each farthest-point Voronoi cell has interior,
by continuity and avoidance of pairwise bisectors. We return the
intervals and query points.

Both reductions use strict exposure~\cite[pp.~253--254 and
Observation~7.13]{dBCKO08}. A point $p$ is a hull vertex exactly
when $\langle u,p-q\rangle>0$ for some $u$ and all other points $q$.
No convex combination of the others qualifies. At a vertex take the
sum of the two outward edge normals, at a segment endpoint the vector
from the other endpoint, and at a singleton any nonzero vector.

Map $a_it+b_i$ to $(a_i,b_i)$. A strict extremum gives $u=\pm(t,1)$.
Conversely perturb $u$ to have $u_2\ne0$ and take $t=u_1/u_2$.
Strictness persists on an open interval. After selecting the coefficient
points, intersect the linear inequalities for each sign to obtain
the intervals, allowing parallel lines.

For sites, a convex combination cannot be uniquely farthest by the
triangle inequality. For a vertex $p$ take $z=-tu$. Then
\[
  \|z-p\|^2-\|z-q\|^2=2t\langle u,p-q\rangle+\|p\|^2-\|q\|^2.
\]
Take $t$ one larger than the maximum of zero and all roots for $q\ne p$.
Both witness constructions take $O(n^2)$ additional time. For
polynomially bounded integer coefficients or sites, use unnormalized
normals. Each finite endpoint or root uses a constant number of
rational operations on input values, so the word RAM bound applies.

\section*{Open question}
Can we find a largest convex subset deterministically in
$O(n^2\log^c n)$ time for some constant $c$ on a word RAM with
$O(\log n)$-bit words and polynomially bounded integer coordinates?
In Section~\ref{sec:packed} only the batch test uses long integers.
It would suffice to find the maximum return length for a batch
and its sublists in near-quadratic time using short words. The
bisection in Lemma~\ref{lem:batch} would then recover a polygon with
only a logarithmic overhead.

\clearpage
\appendix

\section{Implementing the sweep}\label{app:sweep}

We build a network for any offline sequence of point assignments
and interval queries, then bound the number of occupied squares
for the cuts of Section~\ref{sec:cliques}.

\subsection{A network for the queries}\label{app:forest}

\begin{proof}[Proof of Lemma~\ref{lem:cliquesweep}]
We organize the marked keys using the forest merge of van der
Hoog, Rotenberg and Rutschmann~\cite[Theorem~11]{HRR26}. A query
can also span many unmarked keys. We maintain their values in
the gaps between marked keys.

\paragraph{Building the forests.}
The input is the operation sequence from Section~\ref{sec:offline}.
We first construct the index without creating any DAG arcs.
For each dyadic time interval $T$, let $F(T)$ consist of the dyadic
key intervals of length at most $|T|$ containing a key marked during
$T$. Link each interval to its children in the forest, retaining
unary nodes. Let $m_T$ and $r_T$ count nodes and roots. Each root $I$
has length $|T|$ and corresponds to the occupied square $T\times I$.
Hence $\sum_T r_T=Q$.

At a split $T=A\cup B$, with $A$ preceding $B$, call a key interval
\emph{shared} if it occurs in both $F(A)$ and $F(B)$, and \emph{private}
if it occurs in just one. These terms are relative to this split.
Write $k_T$ for the number of shared intervals. The intervals of
$F(T)$ below its roots form the union of the two child forests. Thus
\[
 m_T=m_A+m_B-k_T+r_T,\qquad
 \sum_{T:\,|T|>1} k_T=Q-m_{[H]}\le Q.
\]
The second identity follows by summing the first and using $m_T=r_T$
at time leaves.

Each split has its own list of corresponding records, used later for
the traversal. At $T=A\cup B$ the following procedure returns
$F(T)$ and this list.

\begin{quote}\small
\textsc{Build}$(T)$\par
\quad If $|T|=1$, return the distinct marked singleton keys in order.\par
\quad Build $F(A)$ and $F(B)$ and merge their ordered root lists.\par
\quad Group the merged intervals by dyadic parent, creating one root per parent.\par
\quad For each occupied child position $I$ attach \textsc{Merge}$(I)$ to that root.\par
\smallskip
\textsc{Merge}$(I)$ \quad\emph{Given the records for $I$ in the child forests, if present.}\par
\quad If only one is present, record its owner and return that record unchanged.\par
\quad Otherwise make a new record and list it with the two child-forest records.\par
\quad For each occupied half $J$ of $I$, attach \textsc{Merge}$(J)$ to the new record.\par
\quad Return the new record.
\end{quote}

A \emph{shared interval} thus has three distinct records, one in
each of $F(T),F(A),F(B)$. A maximal \emph{private subtree} has the
same address in $F(T)$ and in its owner. Its interior is never
visited at this split. The two child forests share no records with
each other. A record reused at successive splits occurs along one
ancestor path in the time tree. Links point only downwards. A
traversal uses a stack and the list of correspondences for this
split, leaving the lists for all other splits intact.

Each new root covers at most two roots of $F(A)$ and two of $F(B)$,
so $r_A+r_B\le 4r_T$. Below these lists we inspect at most two
child positions per shared interval. The merge therefore takes
$O(1+r_T+k_T)$ time and space.

\paragraph{Aggregates.}
Each write creates a fresh output node, even if its key has already
been written. For a fixed array state let $V(I)$ denote the set of
current nonempty outputs at keys in $I$. An aggregate for $I$ is
a null pointer if $V(I)=\varnothing$. Otherwise it points to a node
$u$ of the auxiliary DAG such that, for every output $o$,
\[
 \#\{\text{paths from }o\text{ to }u\text{ in the auxiliary DAG}\}
 =
 \begin{cases}
  1 & o\in V(I),\\
  0 & o\notin V(I).
 \end{cases}
\]
We count the path of length zero, so an output can represent its
own singleton.

Combine aggregates only for disjoint ranges in the same state.
Return null if all inputs are null and reuse a sole nonnull
pointer. For two nonnull pointers create a fresh
$\eps$-node with an incoming arc from each. The two sets of outputs
are disjoint because each output belongs to a single key. The path
counts add, with at most one nonzero summand for any $o$. This gives
an aggregate for the union. Apply this operation, \textsc{Join},
successively for a longer list. Each new arc enters a fresh node.
A nonempty answer uses an arc from the node named at query time. No
arc refers to a mutable forest field. Along each arc the creation time strictly increases.
Hence later writes cannot change the paths to an earlier query
or their multiplicities.

\paragraph{Stored values.}
The \emph{hull} of a forest node is the closed interval from its
first to its last marked key, including all intervening keys.
Store its endpoints and aggregate. At a binary node also store the
aggregate of the open gap between the two child hulls. The child
hulls and this gap partition the parent hull. A unary node has its
child's hull. With each root list store the aggregates of the gaps
between root hulls and at both ends of the key range. For an empty
forest there is just one gap, the whole range.

\paragraph{Traversal invariant.}
Call \textsc{Visit} on $[H]$ with all aggregate fields null.
On entry to $T$ the aggregates of $F(T)$ represent the array just
before $T$, and on return they represent the array just after $T$.
Only the forest currently in use has to satisfy this invariant.

\begin{quote}\small
\textsc{Visit}$(T)$\par
\quad If there are no marks, return.\par
\quad If $T$ is a write, set its singleton pointer to a fresh output and return.\par
\quad If $T$ is a query, connect its answer to a fresh input as below and return.\par
\quad For $U=A,B$ in this order, where $A,B$ are the two halves of $T$,\par
\qquad \textsc{Enter}$(T,U)$\quad transfer current values to $F(U)$.\par
\qquad \textsc{Visit}$(U)$\par
\qquad \textsc{Return}$(U,T)$\quad incorporate the writes of $U$ into $F(T)$.
\end{quote}

At a query leaf the only marked keys are its endpoints. A query with distinct
endpoints combines the two singleton hulls and the gap between them.
For equal endpoints it uses the singleton once. Give the fresh
input node of the query one incoming arc from the resulting node,
or none for a null answer. The path counts give the guarantee of
Lemma~\ref{lem:cliquesweep}.

\paragraph{Passing to a child and back.}
At a split, expand the new roots of $F(T)$ and the shared internal
nodes. Stop at maximal private subtrees and shared singletons, which
we call \emph{pieces}. Their hulls are disjoint. An inorder traversal
of this forest lists the piece hulls in key order with their gaps.
Each binary node contributes exactly the gap between the last piece
of its left subtree and the first piece of its right subtree.
Include the gaps between roots and at both ends. There are at most
$2(r_T+k_T)$ pieces, since each is a child of an expanded node.

\begin{quote}\small
\textsc{Enter}$(T,U)$\par
\quad Retain shared singletons and pieces private to $U$.\par
\quad Copy the aggregate fields of shared singletons from $F(T)$ to $F(U)$.\par
\quad Scan the hulls and gaps of the split in key order.\par
\quad Between retained hulls, join all intervening gaps and omitted hulls\par
\qquad into the corresponding gap of $F(U)$. Include both end gaps.\par
\quad Recompute the shared internal records of $F(U)$ in postorder.\par
\smallskip
\textsc{Return}$(U,T)$\par
\quad Copy the aggregate fields of shared singletons from $F(U)$ to $F(T)$.\par
\quad Recompute the shared internal records and new roots of $F(T)$\par
\qquad in postorder, using its original gaps and the current pieces.
\end{quote}

To verify \textsc{Enter}, expand only the shared internal records of
$F(U)$. The remaining pieces are precisely the retained ones, since
an interval private to the other half has no mark in $U$. Thus
the gap locations occur in exactly the order produced by the scan,
with one gap for the whole range if there are no retained pieces.
All joins use disjoint ranges in the entry state. At a binary
record the postorder computation joins the child hulls and their
gap. At a unary record it copies the child pointer. Private pieces
already have current values by address reuse.

By induction $F(U)$ is current when its visit finishes. Its private
pieces already contain the new values in $F(T)$. Shared singletons
transfer their new values by copying. No write in $U$ touches a gap
of the expanded parent or a piece private to the other half, even if
a query spans it. Their original pointers are still correct. This
proves \textsc{Return}. In particular, entering $B$ uses the state
\emph{after} $A$. The two visits together prove the invariant for $T$.

\paragraph{Example.}
Write fresh outputs $a,b,c,d,e,f,g,h$ at keys $1,\ldots,8$ in
times $1,\ldots,8$. At $T=[9,16]$ perform the operations below.
The last column lists all outputs reaching each query, once each.
\begin{center}\small
\begin{tabular}{clll}
\toprule
Half & Time & Operation & Outputs reaching the query\\
\midrule
$A$ & 9 & Query $[1,6]$ & $a,b,c,d,e,f$\\
 & 10 & Write $b'$ at 2 & \\
 & 11 & Write $e'$ at 5 & \\
 & 12 & Query $[2,6]$ & $b',c,d,e',f$\\
\midrule
$B$ & 13 & Query $[1,8]$ & $a,b',c,d,e',f,g,h$\\
 & 14 & Write $b''$ at 2 & \\
 & 15 & Write $g'$ at 7 & \\
 & 16 & Query $[2,7]$ & $b'',c,d,e',f,g'$\\
\bottomrule
\end{tabular}
\end{center}

The children mark $\{1,2,5,6\}$ and $\{1,2,7,8\}$. The interval
$[1,2]$ is shared. Its two singletons are pieces, as are the private
subtrees $[5,6]$ of $A$ and $[7,8]$ of $B$. The gap $[3,4]$
holds $c,d$. On entry to $A$, the right end gap includes $[7,8]$.
On return, $b'$ is copied back at the shared singleton 2, while the
change to $e'$ is already present in the reused subtree $[5,6]$.
On entry to $B$, joining $[3,4]$ with $[5,6]$ gives the gap $[3,6]$
with $c,d,e',f$. Thus the query at 13 sees both changes. The write
at 15 changes the reused subtree $[7,8]$, but the query at 13 still
has a path from $g$ and none from $g'$.

\paragraph{Cost.}
Each traversal visits only new roots, shared records and the roots
of pieces. The description saved at the split supplies the corresponding
records in constant time per visit. Each gap or set-aside hull occurs in one
run of the scan, and each binary combination creates at most one
node and two arcs. Both child visits together cost $O(1+r_T+k_T)$
time and space at the split. The time tree has $O(H)=O(s)$ nodes. There are at most two
singleton records per time leaf. The total cost, including the
bottom-up merges, the downward and return traversals, and the
network itself, is
\[
 O\left(H+\sum_T r_T+\sum_{T:\,|T|>1} k_T\right)
 =O(H+2Q-m_{[H]})=O(s+Q).
\]
\end{proof}

\subsection{The number of occupied squares}\label{app:squares}

\begin{proof}[Proof of Lemma~\ref{lem:cliquesquares}]
For a dyadic side length $d$, a sequence of marks in time order
with monotone keys meets at most $2H/d$ squares of side $d$.
Indeed, the time and key block indices each change at most $H/d-1$
times.

Charge each initialization to its key and the rightmost endpoint
$g(y)$ to $y$. Charge a change generated by (C1) to $z$ and the two
endpoints $g(w),g(w)+1$ created by (S1) to $w$.
A left vertex receives at most two charges and a right vertex
at most three. A (C1) change is charged to its generating vertex $z$,
even though the key written is $r(z)$. If several rules or
vertices give the same mark, we may count it for each of them.

The remaining marks form a constant number of monotone sequences.
The leftmost endpoint $\min L$ is constant. Rule (C2)
writes the nonincreasing keys $a(y)$ at positions $y+1$. Rule (S2) cuts after $x-1$ at position $b(x)$. Since $b(x)$ is
nonincreasing in $x$, increasing sweep positions give decreasing
$x$ across distinct positions. At a common position the queries
run from right to left. Thus the endpoints $x-1$ and $x$, taken
as two separate sequences, are each nonincreasing in time.

Fix $d$ and partition each half into consecutive blocks of
$c=\lceil s/\sqrt d\rceil$ positions, shortening the last if needed.
Call an active vertex \emph{long} at this scale if $\rho(u)\ge c$,
and \emph{short} otherwise. The block of a charged event is determined by the vertex that
generated it. In each block and for each event type consider only
the subsequence charged to its long vertices. Other events retain
their time coordinates but impose no order constraints.

For two such vertices $z<z'$ in one left block we have
$z'-z<c\le\rho(z)$. Since $c\ge2$ in this case, $z'<r(z)$.
The edges $zr(z)$ and $z'f(z')$ force $zf(z')$. If $r(z')>r(z)$,
the two internal edges would force $zr(z')$, contradicting
maximality. Hence
\begin{equation}\label{eq:reachorder}
 f(z)\le f(z'),\qquad r(z)\ge r(z').
\end{equation}
The initializations charged to these long vertices have nondecreasing
keys in time order, since ties in $f$ are processed in increasing key
order. The changes they generate at $f(z)$ have nonincreasing keys
$r(z)$, since tied changes are processed in decreasing key order.

Reflecting~\eqref{eq:reachorder} reverses both the vertex order and
the order of the values. Thus long $w<w'$ in one right block satisfy
$g(w)\le g(w')$ and $l(w)\ge l(w')$. The rightmost endpoints charged
to them are nondecreasing in time. Their splits under (S1) occur at
positions $l(w)$, so earlier distinct positions have weakly larger
$g(w)$. At a common position we visit the queries from right to left.
Consequently the endpoints $g(w)$ and $g(w)+1$, taken separately,
give two nonincreasing subsequences.

There are $O(\sqrt d)$ blocks. The marks charged to long vertices
and the uncharged marks therefore occupy $O(\sqrt d\,H/d)=
O(s/\sqrt d)$ squares. Their total contribution is bounded by a constant times
\[
       \sum_{j=0}^{\log_2 H} s\,2^{-j/2}=O(s).
\]
Since $\rho(u)$ is an integer, a vertex is short only at scales
$d<(s/\rho(u))^2$. It pays for at most three squares at each of at
most $1+2\log_2(s/\rho(u))$ such scales. There are at most $2s$ active vertices, so summing absorbs the
constant per vertex into $O(s)$ and gives the claimed bound.
\end{proof}

\section{Lower bounds for empty polygons}\label{app:empty-lower}

We first force many copies of a middle terrain vertex. Pairing
vertices near the anchor then prevents these copies from being
shared across anchors.

\subsection{A terrain requiring many copies}

\begin{lemma}\label{lem:terrain-witnesses}
There is an $n$-vertex terrain in general position with
$\Omega(n\log n)$ triples $(x,v,y)$, $x<v<y$, each forming a clique.
For any two distinct triples with the same $v$, exchanging their last
vertices makes at least one of the two triples turn strictly clockwise.
The coordinates can be integers of $O(\log n)$ bits.
\end{lemma}

\begin{proof}
Let $q(i)$ be the largest power of two dividing $i$. Begin with the
terrain
\[
   P_i=(i,h_i),\qquad h_i=i^2+\frac{q(i)^2}{4096},
   \qquad 1\le i\le n.
\]
We remove collinearities at the end of the proof. The parabola makes
every triple turn counterclockwise before the heights are increased.
At a vertex $v$ with a large increase, we look for pairs of endpoints
whose chord barely passes above $v$.

Let $h=\lfloor\log_2(n+1)\rfloor$. Fix $v$ among the first $2^h-1$
positions with $q(v)\ge64$, and put $D=q(v)/64$. Both $v$ and $2^h-v$
are positive multiples of $q(v)$. Hence distances up to $2D$ are
available on both sides. For $1\le d\le 2D$ we have
$q(v\pm d)=q(d)$ since $2q(d)$ divides $v$. Write
\[
 \phi(t)=t-\frac{D^2}{t}\quad(t>0),\qquad
 \delta_d=\frac{q(d)^2}{4096d},\qquad R(d)=\phi(d)+\delta_d.
\]
The slopes of $P_{v-d}P_v$ and $P_vP_{v+d}$ are $2v-R(d)$ and
$2v+R(d)$, respectively. Thus if $R(d)>R(u)$ for every $1\le u<d$,
both $v-d$ and $v+d$ see $v$. We call such a distance a record.
Moreover, $P_v$ is strictly below the chord from $P_{v-d}$ to $P_{v+e}$
exactly when $R(d)+R(e)>0$.

\paragraph{Most distances are records.}
Call $d$ bad if it fails to be a record or if $\delta_d>1$.
For a power of two $r$, each $q(d)$ with $r\le d<2r$ is a power
of two at most $r$. There are at most $r/c$ multiples of each such
power $c$ in this interval. Hence
\[
 \sum_{\substack{r\le d<2r\\d\le 2D}}\frac{q(d)^2}{d}
 \le\sum_{\substack{c\le r\\c\text{ a power of two}}}
          \frac{r}{c}\frac{c^2}{r}<2r.
\]
Summing over $r=1,2,4,\ldots,2D$ gives
$\sum_{d=1}^{2D}\delta_d<8D/4096=D/512$.
For every nonrecord $d$ choose an earlier $u$ with $R(u)\ge R(d)$.
Since $\phi'(t)\ge1$,
\[
      d-u\le \phi(d)-\phi(u)\le\delta_u-\delta_d\le\delta_u.
\]
At most $\lfloor\delta_u\rfloor$ later distances can choose $u$.
Thus fewer than $D/512$ distances fail to be records, and fewer than
$D/512$ have $\delta_d>1$. In total fewer than $D/256$ are bad.

\paragraph{Pairing the distances.}
The identity $\phi(D^2/d)=-\phi(d)$ suggests taking
\[
 d=D+8j,\quad j=0,1,\ldots,\lfloor D/16\rfloor,
 \qquad e(d)=\left\lceil D^2/d\right\rceil .
\]
We have $D\le d\le 3D/2$ and $2D/3\le e(d)\le D$.
For $d<d'$ on the grid,
$D^2/d-D^2/d'=D^2(d'-d)/(dd')\ge32/9$.
Thus the right distances are distinct. Discard pairs with a bad
distance on either side. More than $D/16-2D/256>D/20$ pairs remain.

For each remaining pair take the triple $(v-d,v,v+e(d))$.
Both incident edges are visible. Since $\phi$ is increasing and
the corrections $\delta$ are positive, $R(d)+R(e(d))>0$.
The long chord lies strictly above the two incident edges at every
interior horizontal coordinate, so it too is visible.

For two remaining distances $d<d'$, rounding $D^2/d'$ up increases
$\phi$ by at most $13/4$, since $\phi'(t)=1+D^2/t^2\le13/4$ for
$t\ge 2D/3$. It follows that
\[
 R(d)+R(e(d'))\le\phi(d)-\phi(d')+13/4+2
                    \le -8+13/4+2<0.
\]
Thus $(v-d,v,v+e(d'))$ turns strictly clockwise.

\paragraph{Counting triples and removing collinearities.}
For each $6\le j<h$ there are $2^{h-j-1}$ positions with $q(v)=2^j$
in the prefix. Each contributes more than $q(v)/1280$ triples, giving
\[
 \sum_{j=6}^{h-1}2^{h-j-1}\frac{2^j}{1280}
       =\frac{(h-6)2^{h-1}}{1280}=\Omega(n\log n).
\]
Finally add $i^3/(16384n^4)$ to $h_i$. For $i<j<k$ the signed
orientation determinant increases by
\[
   \frac{(j-i)(k-j)(k-i)(i+j+k)}{16384n^4}\ \in\ (0,1/4096).
\]
Every original determinant was a multiple of $1/4096$. Thus all
strict signs are preserved and all zero determinants become positive.
Multiplying the new heights by $16384n^4$ gives integers of magnitude
$O(n^6)$ and preserves visibility.
\end{proof}

For each triple choose one path in an ordered clique DAG. Two paths
with the same middle label $v$ cannot share its node. By
Lemma~\ref{lem:splice} one exchanged path would put $v$ above the
chord between its neighbors, so the endpoints would fail to see one
another. This proves the lower bound in Theorem~\ref{thm:clique}.

\subsection{Forcing different anchors to use different nodes}\label{app:anchors}

Take the terrain of Lemma~\ref{lem:terrain-witnesses} on $m$ vertices.
Scale its horizontal coordinates into $(0,1/10)$, keeping the heights
positive. Map each terrain point $(t,z)$ to $(1/z,t/z)$ and call these
$m$ points the remote points. With $O=(0,0)$, each selected triple
gives an empty convex quadrilateral $O,p,b,q$ by
Lemma~\ref{lem:projection}. Here $p,b,q$ are the images of the triple
in order. For any two distinct triples with the same $b$, one exchange
of the last points still gives a clockwise turn at $b$, since the
inverse projection preserves orientation.

Replace $O$ by $2m$ points on a short arc. For a sufficiently small
$\lambda>0$ let
\[
 R_a=\lambda\bigl(a-a^2/(10m),2a\bigr)\quad(1\le a\le2m),
 \qquad S_i=R_{2i-1},\quad D_i=R_{2i}\quad(1\le i\le m).
\]
The arc is the graph of a strictly convex increasing function of the
horizontal coordinate. Indeed, the horizontal coordinate is strictly
increasing and strictly concave in $a$, while the vertical coordinate
is linear and increasing. Every secant of the arc has slope greater
than two. All remote points are to its right and the slope from any
arc point to any remote point is below $1/5$, since the limiting
slope lies in $(0,1/10)$.

\paragraph{Empty pentagons.}
For each $i$ and each selected triple consider the word
\[
                         S_i,p,b,q,D_i.
\]
It starts at its leftmost point. All cyclic triples containing at most
one arc point turn counterclockwise by continuity from $O,p,b,q$.
Those containing both arc points do so by the slope separation.
All other remote points remain outside by continuity, since none was
on the boundary of the limiting quadrilateral. Earlier arc points
are to the left of $S_i$, and later ones are above the line $D_iq$.
Thus the pentagon is empty. A single choice of $\lambda$ suffices
because there are finitely many strict conditions.

Choose one path for every such word. Two paths sharing the node
labeled $b$ must use the same triple, since otherwise one splice turns
clockwise at $b$. Suppose they use the same triple with $i<j$.
Lemma~\ref{lem:splice} gives a path spelling $S_i,p,b,q,D_j$.
Now $D_i$ is strictly inside the triangle $S_i p D_j$. Its horizontal
coordinate is between those of $S_i$ and $D_j$, it is above $S_i p$
by slope separation, and it is below $S_iD_j$ by strict convexity of
the arc. Hence the spliced word cannot be an empty convex polygon.
The $m$ choices of $i$ therefore multiply the number of required
nodes by $m$, giving $\Omega(m^2\log m)$ labeled nodes on $3m$ points.

\paragraph{Empty hexagons.}
For each $i$ add $T_i=D_i+\eta(1,1)$ and use the word
\[
                         S_i,p,b,q,T_i,D_i.
\]
Choose $\eta>0$ sufficiently small after fixing $\lambda$.
Triples using at most one of $D_i,T_i$ keep their signs by continuity.
Those using both turn counterclockwise because the slope of $D_iT_i$
is one, strictly between the slopes from $D_i$ to the remote points
and the slope of $S_iD_i$. Every old outside point stays outside,
and for $j\ne i$ the new point $T_j$ stays outside as it tends to
$D_j$. The crossed word for $i<j$ still contains the triangle
$S_i p D_j$ in its convex hull. The clockwise turn for distinct
triples is unchanged. Thus the same lower bound holds for empty
hexagons on $4m$ points. Fixing a single $i$ gives
$\Omega(m\log m)$ nodes for one anchor.

All the signs, exclusions and leftmost choices used here are strict.
A sufficiently small generic perturbation gives general position and
distinct horizontal coordinates. We can pad to any sufficiently large
input size by adding at most three points far outside the construction.
The same witnesses apply when polygons of all sizes are allowed.
This proves the empty-polygon lower bounds in
Theorem~\ref{thm:representation}.

\section{A cubic bound for arbitrary output order}\label{app:order}

We relax the order requirement of Lemma~\ref{lem:cubic}. Each
convex hexagon may use any permutation of its six vertices. The
source-to-sink paths must list every feasible set at least once,
each of its vertices exactly once per path, and no infeasible set.

\begin{theorem}\label{thm:order}
For some sets of $n$ points in general position, every such DAG
has $\Omega(n^3)$ labeled nodes.
\end{theorem}
\begin{proof}
Let $A=(1,0)$, $B=(0,1)$, $C=(-1,-1)$. For $i,j,k\in[m]$ take
$A_i=A/(1-\delta i)$, $B_j=B/(1-\delta j)$, $C_k=C/(1-\delta k)$.
For $2\le l\le 2m$ take
\[
 U_l=\frac{A+B}{2-\delta(l+1/2)},\quad
 V_l=\frac{B+C}{2-\delta(l+1/2)},\quad
 W_l=\frac{C+A}{2-\delta(l+1/2)} .
\]
For sufficiently small $\delta>0$ the set
$A_i,U_l,B_j,V_r,C_k,W_s$ is in convex position precisely when
\[
                l\ge i+j,\qquad r\ge j+k,\qquad s\ge k+i.
\]
Indeed,
\[
 \ori(A_i,U_l,B_j)=
 \frac{\delta(l+1/2-i-j)}
 {(1-\delta i)(1-\delta j)(2-\delta(l+1/2))}.
\]
The other two sides are cyclic copies. All other cyclic triples are
strict at $\delta=0$. If the first inequality fails, $U_l$ lies
strictly inside $\triangle A_iB_jC_k$, by the failed side test and
the other two strict half-plane tests. The same holds for the other
failures, regardless of output order. Perturb generically, preserving
these finitely many strict signs.

Call a choice \emph{tight} when all three inequalities are equalities.
For each of the $m^3$ tight choices select one accepting path. At least
$m^3/6!$ of them have the same permutation of the six groups.
Their index tuples, in a common coordinate system, are
\[
                       (i,j,k,i+j,j+k,k+i).
\]
Any four entries determine the tuple. Among triples, precisely
$\{A,B,U\},\{B,C,V\},\{C,A,W\}$ fail to determine it. Indeed two
variables with a sum involving the third suffice, one variable and two
distinct sums suffice, and the three sums can be inverted. The three
exceptional triples intersect pairwise. Thus either the first three
positions of the chosen permutation or the last three determine the tuple.

If the first three suffice, mark the third emission. Otherwise mark
the fourth. In both cases the prefix and suffix \emph{including} the
marked symbol each determine a tight tuple. If two paths share their
marked node, exchange their suffixes. Both new words are feasible.
For each inequality their two slacks add to zero, since the same
coordinate values are redistributed and both original slacks were zero.
All slacks are nonnegative, so both new tuples are tight. A spliced
tuple must equal the first original by its prefix and the second by
its suffix. Thus all marked nodes are distinct. There are $9m-3$
points before padding. Add up to eight points far away to reach
any prescribed sufficiently large $n$.
\end{proof}

\section{Charging a crossing to a supporting line}\label{app:crossings}

We give the geometric argument used in~\eqref{eq:cross}, following
Dey~\cite[Section~3]{Dey98}. Work on the perturbed points of
Lemma~\ref{lem:packing}. Although only edges between internal
vertices were sampled, we take supports of the entire chains.

Suppose that an edge of chain $A$ of
slope $a$ crosses an edge of chain $B$ of slope $b$ at $(x_0,y_0)$,
where $a>b$. For a chain $F$ put
\[
                  H_F(s)=\max_{v\in F}(s x_v-y_v).
\]
The line $y=sx-H_F(s)$ supports $F$ from below. Along an edge
of slope $s$, the function $sx-y$ is constant. It increases on
earlier edges and decreases on later ones. Thus at $s=b$ the
crossed edge of $B$ lies on this line, while the left endpoint
of the crossed edge of $A$ lies strictly below it. At $s=a$
the right endpoint of the crossed edge of $B$ gives the reverse
inequality. Hence
\[
  H_A(b)>b x_0-y_0=H_B(b),\qquad
  H_A(a)=a x_0-y_0<H_B(a).
\]
By continuity the set of $s\in[b,a]$ with $H_A(s)=H_B(s)$ is
nonempty and closed. Take its smallest element $t$. The strict
endpoint inequalities give $b<t<a$.

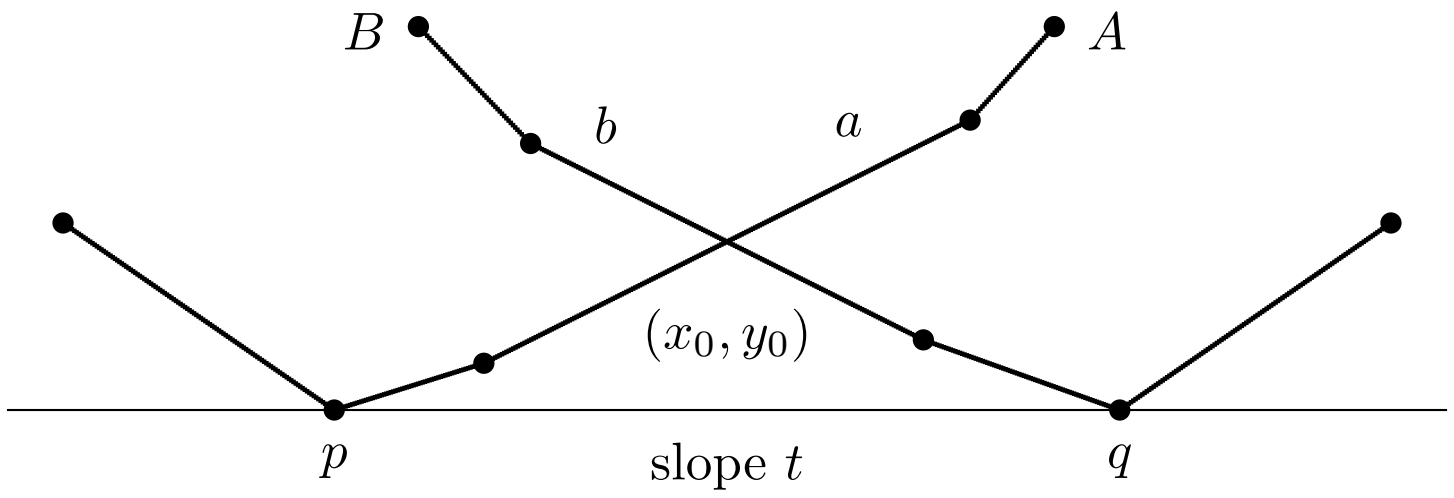
\begin{figure}[ht]
\centering
\setlength{\unitlength}{0.88pt}
\begin{picture}(356,108)(0,-4)
\small
% The common supporting line, drawn horizontally for this example.
\linethickness{0.4pt}
\put(24,16){\line(1,0){308}}
% Chain A. The edge from (126,26) to (230,78) has slope 1/2.
\linethickness{0.85pt}
\qbezier(36,56)(65,36)(94,16)
\qbezier(94,16)(110,21)(126,26)
\qbezier(126,26)(178,52)(230,78)
\qbezier(230,78)(239,88)(248,98)
\put(36,56){\circle*{4}}\put(94,16){\circle*{5}}
\put(126,26){\circle*{4}}\put(230,78){\circle*{4}}\put(248,98){\circle*{4}}
% Chain B. The edge from (136,73) to (220,31) has slope -1/2.
\qbezier(112,98)(124,85.5)(136,73)
\qbezier(136,73)(178,52)(220,31)
\qbezier(220,31)(241,23.5)(262,16)
\qbezier(262,16)(291,36)(320,56)
\put(112,98){\circle*{4}}\put(136,73){\circle*{4}}\put(220,31){\circle*{4}}
\put(262,16){\circle*{5}}\put(320,56){\circle*{4}}
\put(255,97){\makebox(0,0)[l]{$A$}}
\put(105,97){\makebox(0,0)[r]{$B$}}
\put(94,5){\makebox(0,0){$p$}}
\put(262,5){\makebox(0,0){$q$}}
\put(178,4){\makebox(0,0){slope $t$}}
\put(204,77){\makebox(0,0){$a$}}
\put(152,77){\makebox(0,0){$b$}}
\put(178,32){\makebox(0,0){$(x_0,y_0)$}}
\end{picture}
\caption{The common supporting line touches $A$ to the left of the
crossing and $B$ to its right. The pair $(p,B)$ determines the line.}
\label{fig:charge}
\end{figure}

All contacts of the common supporting line with $A$ lie strictly
to the left of $x_0$. Indeed, along the crossed edge of $A$ and
all later edges the function $tx-y$ decreases strictly. Similarly
all contacts with $B$ lie strictly to the right of $x_0$. The two contact sets
are disjoint. Since no three points are collinear, each contact is
unique. Write $p$ for the contact on $A$
and $q$ for the contact on $B$.
Charge this crossing to the pair $(p,B)$, as in
Figure~\ref{fig:charge}.

\paragraph{Recovering the crossing.}
The charge $(p,B)$ determines the supporting line. Once $A$ is
specified as well, it determines the crossing pair.
First recover the line without knowing $A$. It passes
through $p$, supports $B$ from below and touches $B$ at $q$ with
$x_q>x_p$. Thus every vertex $v$ of $B$ satisfies
\[
                  y_v-y_p\ge t(x_v-x_p),
\]
with equality at $q$. For $x_v>x_p$ we may divide by the positive
horizontal difference. Since $q$ is among these vertices, we obtain
\begin{equation}\label{eq:recover}
             t=\min_{v\in B\,:\, x_v>x_p}\sg(p,v).
\end{equation}
A second minimizer would be collinear with $p,q$. Thus the pair
$(p,B)$ fixes both $t$ and $q$. For an internal contact with
neighbors $u,v$ on $A$, uniqueness implies
$\sg(u,p)<t<\sg(p,v)$. This is the open interval used in
Lemma~\ref{lem:packing}.

It remains to show that a fixed chain $A$ gives at most one crossing
charged to $(p,B)$. Every such crossing lies in $x_p<x<x_q$.
All slopes of $A$ to the right of $p$ exceed $t$, and all slopes of
$B$ to the left of $q$ are less than $t$. Hence the height of $A$
minus that of $B$ is strictly increasing on their common domain in
this interval. It vanishes at most once. A zero in the relative
interiors of two edges identifies both edges, even if other chains
cross at that point. This proves the charging assertion.

\paragraph{An explicit bound for $n$ chains.}
\begin{lemma}\label{lem:direct}
Given $n$ increasing chains of $h\ge2$ edges on $n$ points with
distinct horizontal coordinates, a finite mark hits at least
$h/(9n^{1/3})$ chains, counted with multiplicity.
\end{lemma}
\begin{proof}
Let $D$ be the maximum number hit. Then $D\ge1$, which suffices
for $h=2$. Otherwise $M=n/D\le n$
and $C\le4nM\le4n^2$ by~\eqref{eq:cross}. Set $\rho=n^{-1/3}$
in~\eqref{eq:planar}. Then
\[
 (h-2)n/D=E\le3n^{4/3}+n^{-2/3}C\le7n^{4/3}.
\]
Consequently $h\le7Dn^{1/3}+2\le9Dn^{1/3}$.
\end{proof}

\section{Finding a largest convex subset with short words}\label{app:separate}

Here we prove Theorem~\ref{thm:main} using the same windows as in
Section~\ref{sec:windows}. We choose the stopping scale so that we can
test each final mark separately.
No packed counts are needed.

As in Section~\ref{sec:one-turn}, let $b=\lceil\log_2(2n)\rceil$,
let $K$ be the optimum size and compute the maximum number $U$ of
vertices on an increasing or decreasing chain. We have $U\le K\le 2U$.
The preliminary cases of Section~\ref{sec:paths} have already been
handled.

\paragraph{Testing a mark.}
Use the coordinates of Lemma~\ref{lem:support}, with $X=x,Y=y$
for an initial mark. In this
frame compute, from $p$ and with no restriction on the first slope,
the longest increasing and decreasing chains to each $q$ among those
with at most $2U$ edges. This takes two runs of~\eqref{eq:dp}, one
with $Y$ and one with $-Y$. Use initial threshold $-\infty$ for
both. For each $q$ in each run take the largest layer index with a
finite entry, if any. For every common endpoint $q\ne p$, add the
two lengths. Keep a pair with the largest sum of at least three,
if one exists.
To set up the new frame, we need only sort the points by their
new horizontal coordinates. The layer algorithm evaluates pair
slopes as needed and requires no table of slopes in the new frame.

A test combines an increasing and a decreasing chain with the same
endpoints whenever their lengths sum to at least three.
By Lemma~\ref{lem:join}, each resulting pair gives a convex polygon.
The coordinate change is invertible and preserves convex position.
If the mark $(p,\theta)$ hits the lower chain of an optimum,
Lemma~\ref{lem:support} makes $p$ its leftmost vertex in this frame.
Each of its two chains in the new frame has at most $K-1<2U$
edges. Thus the test finds an optimum. This argument uses the
bound on the size of a polygon, so there is no need to recompute
$U$ after the coordinate change.

\subsection{Choosing the starts}\label{sec:rounds}

If $U^3\le 1024nb^2$, test the $n$ initial marks $(p,-\infty)$.
Otherwise put
\begin{equation}\label{eq:short-stop}
          d=\lceil n/U\rceil,\qquad
          t_*=\max\{t\in\{4,8,16,\ldots\}:8t\le U\}.
\end{equation}
In this case $U>32$, since $U\le n$. Thus $t_*$ exists and
$U/16<t_*\le U/8$.

Use the selection procedure of Section~\ref{sec:windows} with the
stopping scale in~\eqref{eq:short-stop}. Run it on the sheared points $(x,y)$ and on their
reflections $(x,-y)$. In each run start with the marks specified
there for $s_4=64d\cdot4$. At scales $t=4,8,\ldots,t_*$, extend
by $t$ edges within the windows for $s_t=64dt$ and choose new
marks by Lemma~\ref{lem:hitting}. The extensions use the fixed
coordinates of the run and each mark's threshold. Test only the
final marks, each in its own frame and on the full point set.

Keep a largest polygon found in any test. To recover it in cyclic
order, follow the two chains using their stored predecessors and
traverse one in reverse, omitting repeated endpoints. Undo the
coordinate changes and reverse the cyclic order if the run used
a reflection.

\subsection{Correctness}\label{sec:correctness}

\begin{proof}[Proof of correctness for Theorem~\ref{thm:main}]
It suffices that one tested mark hits an optimum. This holds in
the first case since every polygon has a leftmost vertex.

In the second case fix an optimum. In one of the two runs its longer
chain $C_0,\ldots,C_a$ is increasing. The proof of
Lemma~\ref{lem:dense} applies with the new $t_*$, since $U>32$,
$dU\ge n$ and $t_*\le U/8$. Fix the resulting index $i$.

At the start of scale $t$ some optimum agrees with this one
outside positions $i,\ldots,i+t-1$ on the longer chain, and a
current mark hits it at one of these positions. At $t=4$ take
the original optimum. The gap just above $\sg(C_{i-1},C_i)$ hits
at $C_i$, and the rank bound ensures that its mark was included.

The induction step is the same as in the proof of
Theorem~\ref{thm:packed}. For a hit at $j$, the endpoint at $j+t$
is unchanged since $i+t\le j+t<i+2t$. The rank bound puts the
entire piece in the assigned window. Replacing it preserves
optimality by Lemmas~\ref{lem:replace} and~\ref{lem:join}, and a
new mark hits the replacement strictly between $j$ and $j+t$.
Thus a final mark hits an optimum. Testing this mark separately
finds one.
\end{proof}

\subsection{Total time}\label{sec:total}

\begin{proof}[Time bound in Theorem~\ref{thm:main}]
Sorting slopes and computing $U$ take $O(n^2b)$ time. A separate
test takes $O(nUb)$ by Lemma~\ref{lem:layer}, including sorting
in the new frame, scanning the layers and recovering a polygon.
If $U^3\le1024nb^2$, all $n$ tests together take
$O(n^2Ub)=O(n^{7/3}b^{5/3})$ time.

Otherwise $n\le dU\le 2n$ and $dt\le dU/8\le n/4$ at every scale.
The window estimates in Section~\ref{sec:windows}, before
substituting the stopping scale, give
\[
 \begin{aligned}
 \text{time for selection} &\quad O(nd^{3/2}t_*b^2+nd^2b^3),\\
 \text{number of final marks} &\quad
       O\bigl((n\sqrt d/t_*+nd/t_*^2)b\bigr).
 \end{aligned}
\]
Since $t_*=\Theta(U)$, multiplying the second bound by the cost
per test gives $O(n^2\sqrt d\,b^2+n^2db^2/U)$. We have
$n/U\le d$ and $dU\le2n$, so selection and testing together cost
\[
                O(n^2\sqrt d\,b^2+nd^2b^3).
\]
Now $d^3b^2\le (2n/U)^3 b^2\le n^2$ by the branch condition.
Substituting $d\le n^{2/3}/b^{2/3}$ bounds both terms by
$O(n^{7/3}b^{5/3})$. The space is at most the running time.
\end{proof}

\subsection{Bit complexity of the geometric tests}\label{sec:words}

\begin{lemma}\label{lem:words}
For polynomially bounded integer coordinates, the algorithms of
Theorems~\ref{thm:empty} and~\ref{thm:main} use $O(\log n)$-bit words.
Each geometric test takes a constant number of word operations.
\end{lemma}

\begin{proof}
Store each point by its original index. The shear uses only
$\ymin,\ymax,\delta$ from Section~\ref{sec:reduction}. A constant number
of additions, subtractions, multiplications and divisions on the
input integers produces rational numbers with $O(\log n)$-bit
numerators and denominators. We check that the number of operations
in any one such expression is independent of the search depth.

For Theorem~\ref{thm:empty}, an anchor determines the translation
and projection~\eqref{eq:project} directly from the sheared points.
A hull edge or a query ray is determined by two projected points.
Thus both a comparison of two slopes and the test
$Y_i-\lambda X_i>c$ against a ray have constant-size expressions.
Descending a search tree changes the vertex tested, leaving the
defining pair of the ray unchanged.

For Theorem~\ref{thm:main}, a finite mark stores the two input pairs
whose slopes define its midpoint in the fixed, possibly reflected,
coordinates. Each test frame~\eqref{eq:frame} is computed directly
from these coordinates and the mark. No test transforms the output
of an earlier test. In any frame store a finite $T_\ell(u)$ for
$\ell>0$ by the last edge of its witnessing chain. By~\eqref{eq:dp}
its value is the slope of that edge, irrespective of $\ell$. A meeting
parameter is likewise a pair slope. Both activation comparisons and
comparisons of $y_v-\lambda x_v$ at simultaneous events therefore
have constant expression size. The initial threshold is a mark slope
or a sentinel.

Cross multiplication now suffices for all comparisons. Ranks, indices,
addresses and counters are polynomially bounded, and a path score
for cardinality is at most $n$. Compute $b$ by doubling, $d$ by
binary search and $t_*$ by doubling. The branch and stopping tests
compare products of a constant number of polynomially bounded
integers. This proves both word RAM bounds.
\end{proof}

\section*{Lean formalization}\label{sec:lean}
The \href{https://github.com/ebworm/ConvexLean/blob/934494188b7c2832b3936460ea5d07b7c6b424a2/docs/ArXiv-v1-Coverage.md}{correspondence table} in
\href{https://github.com/ebworm/ConvexLean/releases/tag/r33-arxiv-v1}{ConvexLean R33}~\cite{ConvexLean} maps all 33 numbered results
and both numbered definitions of \arxivref{2612.43442v1} to Lean declarations.
The numbering is unchanged. For Theorems~\ref{thm:empty}--\ref{thm:main},
Lean verifies optimality, RAM operation counts, the space bound for the
empty problem and the bounds on packed integer and word lengths.
Exact counting costs are measured in arithmetic operations.

Appendix~\ref{app:separate} follows the short-word algorithm of R33.
It uses the window selection of Section~\ref{sec:windows} and tests
the selected starts separately. For Theorem~\ref{thm:packed} the
verified bound is $O(n^2\log^2 n)$ bits per packed integer.
Sections~\ref{sec:area} and~\ref{sec:vis} distinguish the verified
implementations from the alternative subroutines cited there.
The correspondence concerns the statements and bounds.

The \href{https://doi.org/10.5281/zenodo.25825094}{archived logs} record a clean build of
1,276 modules with Lean~4.37.0. The audit of 1,607 declarations found
only \texttt{propext}, \texttt{Classical.choice} and \texttt{Quot.sound}.
Both the Lean and exact-rational regression checks passed.

\ifanonymous\else
\section*{Acknowledgments}
We thank Benyu Wang\footnote{University of Michigan, Ann Arbor, MI, USA.
\href{mailto:benyuw@umich.edu}{\texttt{benyuw@umich.edu}}}
for constructive suggestions on the near-quadratic algorithm for
finding a convex polygon with the maximum number of vertices
(Theorem~\ref{thm:packed}).
\fi

\section*{AI methodology}
We used GPT Astra 6.3 to explore algorithmic ideas, develop proof
arguments and check examples. We also used ChatGPT to draft and
revise the text and to write small-instance checks comparing parts
of the algorithms with direct enumeration. These checks supplement
the proofs. The author takes full responsibility for the results
and their presentation.

\end{document}